\documentclass[10pt,letterpaper,twocolumn]{article}

\usepackage[T1]{fontenc}
\usepackage[margin=0.75in]{geometry}
\usepackage{microtype}
\usepackage{amsmath}
\usepackage{txfonts}
\usepackage{graphicx}
\graphicspath{{./}{figures/}{figures/ch7/}}
\usepackage{booktabs}
\usepackage{multirow,tabularx}
\usepackage{caption}
\usepackage{subfig}
\usepackage{placeins}
\usepackage{chemformula}
\usepackage[numbers,sort&compress]{natbib}
\usepackage[hidelinks]{hyperref}

\let\ce\ch
\newcommand{\etal}{\textit{et al.}}

\title{\normalfont\LARGE Morphology of Three-Dimensional Wedge and Cone-induced Hydrogen-Air Oblique Detonation Waves}
\author{Suryanarayan Ramachandran and Suo Yang\\[0.6em]
\small\itshape Department of Mechanical Engineering, University of Minnesota -- Twin Cities,\\
\small\itshape Minneapolis, MN 55455, USA\\[0.3em]
\small Corresponding author: \texttt{suo-yang@umn.edu}}
\date{}

\begin{document}
\twocolumn[
\begin{@twocolumnfalse}
\maketitle

\noindent\rule{\textwidth}{0.4pt}\par\smallskip
\begin{abstract}
We present high-resolution three-dimensional (3D) viscous reacting Navier--Stokes simulations of wedge-induced and cone-induced oblique detonation waves (ODWs) in stoichiometric \ce{H2}/air using AMReX-Combustion PeleC with adaptive mesh refinement and a detailed 9-species, 21-reaction chemical kinetic mechanism. Under identical inflow thermochemical conditions and compression angles ($\theta = 24^\circ$), the 3D wedge and cone exhibit a common five-zone spatial hierarchy: an attached oblique shock wave (OSW), a smooth Zeldovich--von Neumann--D\"oring-like ODW, a pseudo-cellular region, an irregular cellular region, and a downstream regular cellular region. On the wedge, the absence and subsequent emergence of right-running transverse waves (RRTWs) distinguish the predominantly three-sided pseudo-cells from irregular cells with four or more sides. Both geometries exhibit transverse-wave-associated jetting and complex internal shear-layer structures. Extending the conical domain from $0.5$ to $1.5\ \mathrm{cm}$ axially captures all five zones, while the full $360^\circ$ cone suppresses symmetry-boundary-induced cell distortions and localized decoupling. The compact wedge domain captures the onset of regular cellularity but not its complete relaxation. At $t = 3.5\ \mu\mathrm{s}$, the wedge exhibits a fourfold shorter OSW length ($0.08$ vs.\ $0.32\ \mathrm{cm}$), steeper ODW angle ($25.12^\circ$ vs.\ $10.0^\circ$ relative to the solid wall), approximately $200\ \mathrm{K}$ higher post-detonation temperatures, and a threefold higher resolved peak volumetric heat release rate than the full cone. These differences are consistent with the additional gas-dynamic relief associated with conical compression, although reaction-zone resolution differs between configurations. The results establish a common morphological framework for 3D ODWs while quantifying the geometry-dependent spatial development and thermochemical characteristics relevant to detonation-based propulsion.
\end{abstract}

\par\smallskip\noindent\rule{\textwidth}{0.4pt}\par\vspace{1em}
\end{@twocolumnfalse}
]

\section{Introduction}\label{intro}

The shock-induced combustion ramjet (shcramjet) and the ram accelerator (RAMAC) hold considerable promise for pushing the frontiers of high hypersonic ($M = 8\text{--}17$) flight, rapid orbital access, and interplanetary propulsion \cite{Rosato2021,Kailasanath2000,Urzay2018}. Common to both propulsion concepts is the use of shock-induced combustion (SIC) over a forebody compression surface---such as a planar wedge \cite{Rosato2021,Li1994}, double wedge \cite{Honghui2022}, axisymmetric cone \cite{Kailasanath2000,Han2019,Abisleiman2025}, or double-cone inlet---to compress and ignite a premixed hypersonic fuel--air stream \cite{Jiang2021,Wolanski2013}. Because heat release in a standing Oblique Detonation Wave (ODW) takes place within a thin, shock-coupled reaction zone without moving turbomachinery, detonation-based combustors can deliver higher thermodynamic efficiency in a more compact and lighter airframe than conventional deflagration-based supersonic combustion ramjets (scramjets) \cite{Wolanski2013,Navligu2026}. Quite naturally, understanding the stabilization and finer structure of the ODW becomes critically important for designing practical shcramjet and RAMAC combustors.

Early ballistic-range experiments by Lehr \cite{Lehr1972} and subsequent studies on hypervelocity projectiles in combustible mixtures \cite{Lefebvre1995,Matsuo1995,Ju1998,Shang2024} demonstrated that shock-induced combustion transitions into a coupled detonation wave once the post-shock ignition Damk\"ohler number exceeds a critical kinetic threshold. Analytical Rankine--Hugoniot shock-polar analyses by Gross \cite{Gross1963} and Pratt \etal\ \cite{Pratt1991} then classified standing ODWs into underdriven, Chapman--Jouguet (CJ), and overdriven branches, showing that weak underdriven solutions cannot remain stably attached to a compression ramp. Experimentally sustaining stationary ODWs under realistic shcramjet conditions has historically been hampered by millisecond test durations in impulse wind and shock tunnels. Although Rosato \etal\ \cite{Rosato2021} achieved a major milestone by stabilizing a Mach 5 hydrogen--air ODW over a wedge for roughly $3\ \mathrm{s}$ in a converging--diverging nozzle facility, revealing slight front oscillations driven by post-shock flow unsteadiness, experimental diagnostics still cannot resolve the micron-scale shock--reaction coupling inside the ODW front.

Despite this experimental progress, the finer multi-scale structure of the ODW can still only be inferred and studied in detail from numerical simulations. Over the past three decades, the computational ODW literature has explored initiation \cite{Wang2015,Teng2012,Teng2017}, stabilization \cite{Ghorbanian1996,DaSilva2000}, morphology \cite{Teng2021,Teng2014}, and hysteresis \cite{Liu2018} (see the comprehensive review by Jiang and Teng \cite{JiangTeng2022}). Early simulations by Li \etal\ \cite{Li1994} identified the induction zone, deflagration wave, and multi-wave initiation structure behind a wedge-induced Oblique Shock Wave (OSW), while subsequent parametric studies mapped how inflow Mach number, wedge angle, mixture stratification, and activation energy separate smooth, curved OSW-to-ODW transitions from abrupt transitions marked by a distinct Multi-Wave Point (MWP) \cite{Yang2018,Fang2017,Zhang2018,Yang2019,Zhang2019,Sun2023}.

Nonetheless, high-fidelity ODW simulations face three stringent physical and numerical requirements. First, accurate multi-step chemical kinetics are essential for representing realistic fuel oxidation \cite{Zhang2019,Desai2023,Xu2024}. While single-step Arrhenius models capture global trends, detailed mechanisms reproduce crossover-temperature radical buildup (\ce{HO2}, \ce{OH}) and ignition delay sensitivity; indeed, Desai \etal\ \cite{Desai2023} showed that including non-thermal termolecular reactions in detailed \ce{H2}/air kinetics shifts the induction length and smooth-to-cellular transition location by close to $30\%$. Second, much of the existing literature relies on the inviscid Euler equations rather than the viscous Navier--Stokes equations, treating the solid surface as a slip wall. As Fang \etal\ \cite{Fang2019} and Bachman and Goodwin \cite{Bachman2021} demonstrated, neglecting viscous boundary-layer growth and shock--boundary-layer interactions (SBLIs) can significantly alter ignition distances and transition patterns. Third, resolving the hierarchical evolution of transverse waves (TWs) and detonation cells downstream of the MWP requires sub-10-micron grid spacing over multi-centimeter domains \cite{Choi2007,Teng2015,Verreault2013}.

In a previous two-dimensional (2D) viscous study using detailed \ce{H2}/air kinetics and Adaptive Mesh Refinement (AMR) down to $0.78\ \mu\mathrm{m}$, the authors \cite{Ramachandran2024} uncovered the physical mechanisms behind the multi-zonal structure of an abruptly transitioning ODW. That work showed that the 2D front consists of four zones: an unreacted OSW (Zone A), a smooth Zeldovich--von Neumann--D\"oring (ZND)-like ODW free of transverse waves (Zone B), a ``pseudo-cellular'' region populated solely by a single family of Left-Running Transverse Waves (LRTWs, Zone C) resembling single-headed spinning or zig-zag detonations \cite{Kellenberger2020,Tsuboi2009}, and a multi-headed cellular region where Right-Running Transverse Waves (RRTWs) form and collide with LRTWs (Zone D). Furthermore, head-on LRTW--RRTW collisions in Zone D were shown to generate counter-rotating vortex pairs (CVPs) and localized hypersonic ``micro-jets'' ($M_{\mathrm{jet}} \approx 8.3$), extending the micro-jetting cell-regeneration mechanism known from Normal Detonation Waves (NDWs) \cite{Mach2011,Meagher2022,Sow2021,LauChapdelaine2021,Meagher2023} to standing oblique detonations.

In practical hypersonic engines, however, ODWs are inherently three-dimensional (3D), stabilized over finite-span planar ramps or axisymmetric conical centerbodies. Extending the flow to 3D introduces spanwise and azimuthal degrees of freedom that alter transverse-wave propagation, micro-jet collision geometry \cite{Suryanarayan2025,Dushe2026}, and post-shock flow expansion. Yet 3D numerical studies of ODWs remain sparse. Han \etal\ \cite{Han2019} carried out early 3D Euler simulations of conical ODWs with single-step chemistry, noting that conical curvature weakens the leading shock, delays detonation initiation, lowers the stabilization angle relative to a 2D wedge, and resists detachment. More recently, Yao \etal\ \cite{Yao2024} examined stereoscopic cellular patterns in 3D ducts, Zhang and Teng \cite{ZhangTeng2026} studied tongue-shaped ODW morphologies in elliptical channels, and Abisleiman \etal\ \cite{Abisleiman2025} simulated 3D conical ODWs, highlighting the role of conical curvature in wave stabilization and total-pressure recovery. In a preliminary conference study by the authors, Euteneuer \etal\ \cite{Euteneuer2026} observed a fifth downstream morphological zone in 3D simulations of a wedge and a cone conducted with separate solvers (OpenFOAM/detonationFOAM and PeleC), without isolating solver-independent geometric scaling or identifying the physical origin of the 3D transverse-wave families. To the best of the authors' knowledge, no archival study to date has performed a direct, side-by-side comparison of 3D wedge-induced and cone-induced ODWs in stoichiometric \ce{H2}/air using detailed chemistry and the viscous Navier--Stokes equations within a single solver framework---a gap that we address in the present work.

Here, we perform high-resolution 3D viscous AMR simulations of both a wedge-induced ODW and a cone-induced ODW in stoichiometric \ce{H2}/air using AMReX-Combustion PeleC \cite{HenrydeFrahan2023} under identical inflow thermochemical conditions and compression angles ($\theta = 24^\circ$). The 2D wedge, 3D wedge, and full-cone configurations are evaluated at a consistent physical time instant ($t_{\mathrm{end}} = 3.5\ \mu\mathrm{s}$), supplemented by systematically scaled quarter-cone simulations. The rest of the paper is outlined as follows. Section~\ref{sec:ch7_method} describes the numerical methodology, computational domains, boundary conditions, and GPU memory scaling. Section~\ref{sec:ch7_results} presents the results across three subsections: Section~\ref{sec:ch7_cone} examines the cone-induced ODW, domain-length requirements, and symmetry-boundary effects; Section~\ref{sec:ch7_wedge} analyzes the five-zone structure of the 3D wedge-induced ODW and compares it with the 2D baseline; and Section~\ref{sec:ch7_comp_wedge_cone} compares wave angles, zone lengths, and ODW-normal gas-dynamic and thermochemical profiles between the wedge and cone. Finally, Section~\ref{sec:ch7_conclusions} summarizes the main conclusions.

\section{Methodology and Computational Domains}
\label{sec:ch7_method}

\subsection{Numerical Framework and Inflow Conditions}
\label{sec:ch7_numerics}

All 3D wedge, 3D quarter-cone, 3D full-cone, and 2D baseline simulations in this study are performed using AMReX-Combustion PeleC~\cite{HenrydeFrahan2023}, a compressible reacting flow solver built on the AMReX load-balanced AMR framework. Its capability has been demonstrated in prior publications for simulating normal detonation waves in macro- and micro-channels~\cite{Suryanarayan2023,Ramachandran2023PF} as well as 2D wedge-induced ODWs~\cite{Ramachandran2024}. PeleC solves the full set of unsteady, compressible reacting Navier--Stokes equations governing the conservation of mass, momentum, total energy, and species mass fractions with detailed multi-step chemistry and mixture-averaged transport properties.

Solid wedge and conical surfaces are represented on Cartesian meshes using an Embedded Boundary (EB) cut-cell formulation. Hyperbolic convective fluxes and shock capturing are computed using the hybrid Piecewise Parabolic Method (PPM) / Weighted Essentially Non-Oscillatory (WENO) scheme of Motheau and Wakefield~\cite{Motheau2020}, where cell-face states are reconstructed via a seventh-order WENO-Z stencil~\cite{Borges2008} paired with a Riemann solver, while viscous and diffusive fluxes are discretized with second-order central differences. Time integration uses a third-order accurate Spectral Deferred Correction (SDC) scheme~\cite{Nonaka2012,Grout2017} with two SDC iterations per time step, tightly coupling advection, diffusion, and chemical reactions. Stiff chemical kinetics are integrated using the CVODE solver from SUNDIALS~\cite{Hindmarsh2005,Serban2005} with GMRES Krylov-subspace preconditioning, employing the validated 9-species (\ce{H2}, \ce{O2}, \ce{H}, \ce{O}, \ce{OH}, \ce{HO2}, \ce{H2O2}, \ce{H2O}, \ce{N2}), 21-reaction \ce{H2}/air mechanism of Li~\etal\ \cite{Li2004}.

To enable an apples-to-apples comparison between planar and conical geometries within a single solver, identical inflow thermochemical conditions and compression angles are prescribed across every configuration, matching Case~2 of Teng~\etal\ \cite{Teng2021} and our previous 2D benchmark~\cite{Ramachandran2024}. A premixed stoichiometric ($\phi = 1.0$) \ce{H2}/air mixture enters the domain along the axial ($z$) direction at conditions corresponding to a flight altitude of $H_0 = 15\ \mathrm{km}$: static pressure $p_{\mathrm{in}} = 549.8\ \mathrm{kPa}$, static temperature $T_{\mathrm{in}} = 929.8\ \mathrm{K}$, and axial inflow velocity $V_{z,\mathrm{in}} = 2697\ \mathrm{m/s}$, corresponding to an inflow Mach number of $M_{\mathrm{in}} = 10$. Both the wedge inclination angle and the cone half-angle are fixed at $\theta = 24^\circ$. No-slip, adiabatic wall boundary conditions are applied along the solid wedge and cone surfaces through the EB cut-cell interface, with supersonic inflow at the upstream boundary and zero-gradient outflow conditions at the downstream and far-field exit boundaries. Dynamic AMR re-gridding is performed every two time steps based on local temperature gradients and vorticity magnitude so that the finest mesh level remains tightly focused around the oblique shock wave (OSW), the ODW front, and post-shock shear layers.

\subsection{Computational Domains, Grids, and GPU Memory Scaling}
\label{sec:ch7_domains}

Because conical and planar ODWs exhibit markedly different induction lengths and spatial footprints, six computational configurations were designed across five distinct domains to resolve both geometries accurately while evaluating grid convergence, domain-length sufficiency, and lateral boundary-condition effects. Table~\ref{tab:ch7_sim_cases} summarizes the domain dimensions, base grids, AMR levels, finest spatial resolutions ($\Delta x_{\mathrm{finest}}$), grid points per 1D Zeldovich--von Neumann--D\"oring (ZND) induction zone length ($\Delta_{\mathrm{ind}}$), and lateral boundary conditions across all simulations.

\begin{table*}[tp]
\centering
\caption{Summary of computational domains, base grids, AMR levels, finest spatial resolutions ($\Delta x_{\mathrm{finest}}$), grid points across the 1D ZND induction zone ($\Delta_{\mathrm{ind}}$), and lateral boundary conditions simulated in PeleC ($p_{\mathrm{in}} = 549.8\ \mathrm{kPa}$, $T_{\mathrm{in}} = 929.8\ \mathrm{K}$, $V_{z,\mathrm{in}} = 2697\ \mathrm{m/s}$, $\theta = 24^\circ$, $\phi = 1.0$).}
\label{tab:ch7_sim_cases}
\footnotesize
\resizebox{\textwidth}{!}{%
\begin{tabular}{@{}lccccc@{}}
\toprule
\textbf{Configuration} & \textbf{Domain ($X \times Y \times Z$)} & \textbf{Base Grid + AMR} & \textbf{$\Delta x_{\mathrm{finest}}$ ($\mu\mathrm{m}$)} & \textbf{Pts / $\Delta_{\mathrm{ind}}$} & \textbf{Lateral BCs} \\
\midrule
2D Wedge Baseline & $0.5 \times 0.375\ \mathrm{cm}^2$ & $256 \times 192 + 3\ \mathrm{AMR}$ & $2.44$ & $12.8$ & --- \\
3D Extruded Wedge & $0.5 \times 0.375 \times 0.5\ \mathrm{cm}^3$ & $256 \times 192 \times 256 + 3\ \mathrm{AMR}$ & $2.44$ & $12.8$ & Periodic (also Symmetry) \\
3D Quarter-Cone (Small, Coarse) & $0.5 \times 0.5 \times 0.5\ \mathrm{cm}^3$ & $128 \times 128 \times 128 + 3\ \mathrm{AMR}$ & $4.88$ & $6.25$ & Symmetry (cut planes) \\
3D Quarter-Cone (Small, Fine) & $0.5 \times 0.5 \times 0.5\ \mathrm{cm}^3$ & $256 \times 256 \times 256 + 3\ \mathrm{AMR}$ & $2.44$ & $12.5$ & Symmetry (cut planes) \\
3D Quarter-Cone (Large) & $1.5 \times 1.5 \times 1.5\ \mathrm{cm}^3$ & $256 \times 256 \times 256 + 3\ \mathrm{AMR}$ & $7.32$ & $4.26$ & Symmetry (cut planes) \\
3D Full Cone (Primary) & $3.0 \times 3.0 \times 1.5\ \mathrm{cm}^3$ & $384 \times 384 \times 192 + 3\ \mathrm{AMR}$ & $9.76$ & $3.19$ & Zero-gradient far-field \\
\bottomrule
\end{tabular}%
}
\end{table*}

\begin{figure*}[tp]
    \centering
    \subfloat[Extruded Wedge]{\includegraphics[width=0.75\textwidth,height=0.31\textheight,keepaspectratio]{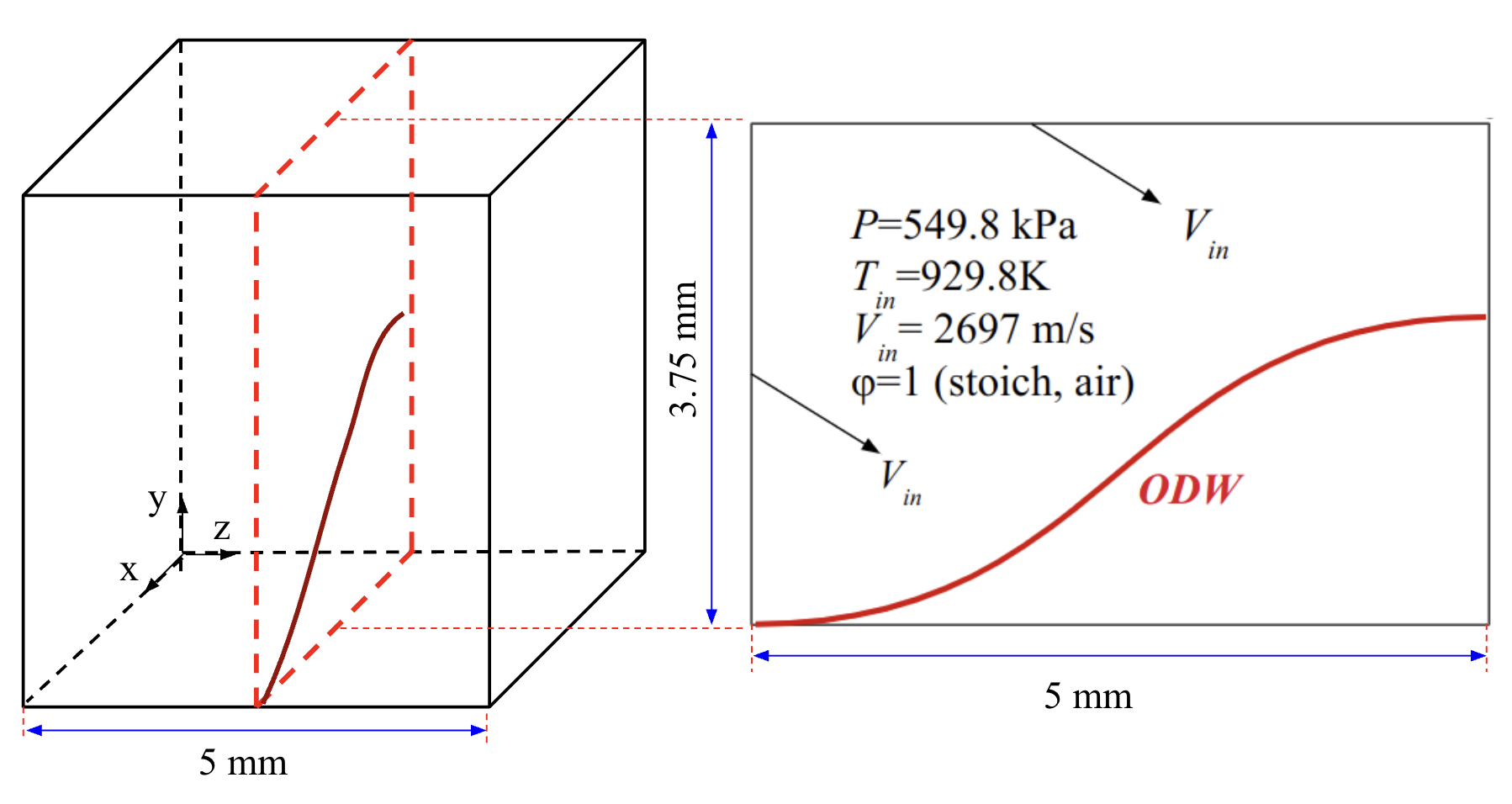}}
    \par\medskip
    \subfloat[Quarter Cone]{\includegraphics[width=0.45\textwidth,height=0.31\textheight,keepaspectratio]{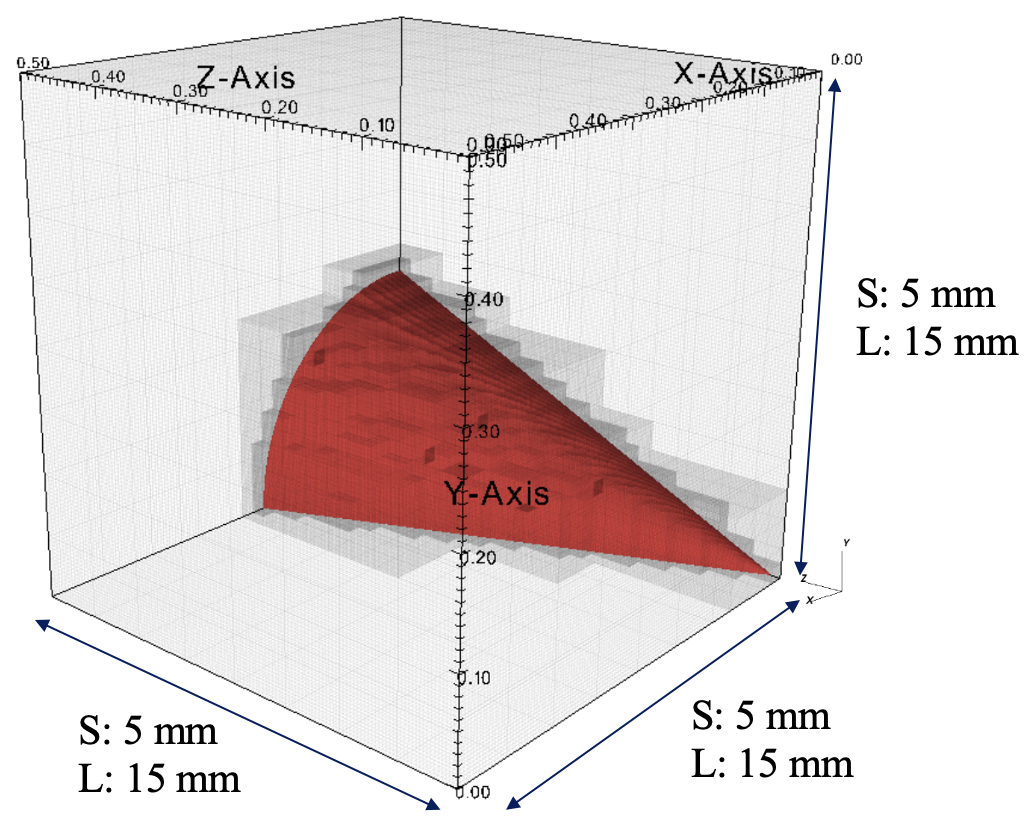}}
    \subfloat[Full Cone]{\includegraphics[width=0.45\textwidth,height=0.31\textheight,keepaspectratio]{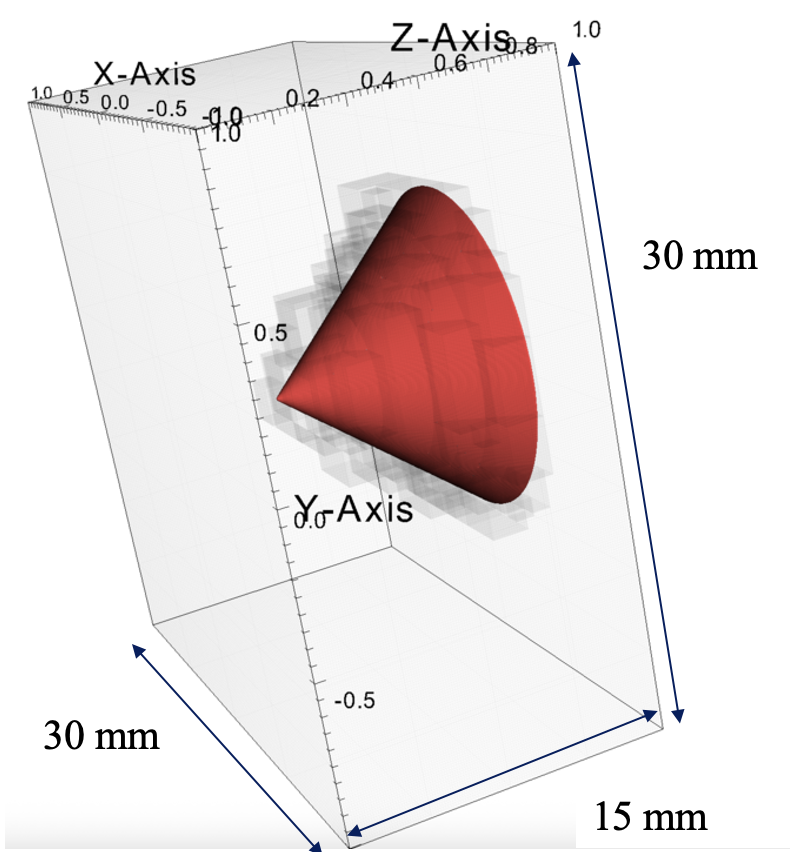}}
    \caption{Schematic of the computational domains and boundary conditions simulated in PeleC: (a) 3D extruded wedge ($0.5 \times 0.375 \times 0.5\ \mathrm{cm}^3$), (b) small ($0.5 \times 0.5 \times 0.5\ \mathrm{cm}^3$) and large 3D quarter-cone  ($1.5 \times 1.5 \times 1.5\ \mathrm{cm}^3$), and (c) 3D full cone ($3.0 \times 3.0 \times 1.5\ \mathrm{cm}^3$), all under identical stoichiometric \ce{H2}/air inflow conditions ($p_{\mathrm{in}} = 549.8\ \mathrm{kPa}$, $T_{\mathrm{in}} = 929.8\ \mathrm{K}$, $V_{z,\mathrm{in}} = 2697\ \mathrm{m/s}$, $\theta = 24^\circ$).}
    \label{fig:ch7_domains}
\end{figure*}

For the planar geometry, the \textbf{3D extruded wedge} occupies a compact $0.5 \times 0.375 \times 0.5\ \mathrm{cm}^3$ domain as shown in Fig.~\ref{fig:ch7_domains}(a). The domain is discretized with a $256 \times 192 \times 256$ base mesh and 3 AMR levels, yielding $\Delta x_{\mathrm{finest}} = 2.44\ \mu\mathrm{m}$ ($12.8\ \mathrm{pts}/\Delta_{\mathrm{ind}}$). A \textbf{2D wedge baseline} ($0.5 \times 0.375\ \mathrm{cm}^2$) is simulated with the exact same base resolution and AMR hierarchy ($256 \times 192 + 3\ \mathrm{AMR}$, $\Delta x_{\mathrm{finest}} = 2.44\ \mu\mathrm{m}$) to isolate three-dimensional effects directly. Along the spanwise direction of the 3D wedge, both symmetry and periodic boundary conditions were evaluated; as discussed in Section~\ref{sec:ch7_wedge}, periodic boundary conditions are adopted for the primary wedge analysis to eliminate artificial spanwise wall reflections. Because the wedge initiates an ODW over a substantially shorter axial distance than the cone, retaining a $0.5\ \mathrm{cm}$ axial domain for the wedge maximizes spatial resolution per GPU within the available allocation. 

For the axisymmetric conical geometry, three progressively expanded domains were constructed as outlined in Fig.~\ref{fig:ch7_domains}(b) and (c):
\begin{enumerate}
    \item \textbf{Small 3D Quarter-Cone ($0.5 \times 0.5 \times 0.5\ \mathrm{cm}^3$):} Matched in axial length to the $0.5\ \mathrm{cm}$ wedge domain, with symmetry boundary conditions imposed on the two orthogonal meridional cut-planes and zero-gradient outflow on the outer faces. Two meshes were tested to evaluate grid sensitivity: a coarse grid ($128^3 + 3\ \mathrm{AMR}$, $\Delta x_{\mathrm{finest}} = 4.88\ \mu\mathrm{m}$, $6.25\ \mathrm{pts}/\Delta_{\mathrm{ind}}$) and a fine grid ($256^3 + 3\ \mathrm{AMR}$, $\Delta x_{\mathrm{finest}} = 2.44\ \mu\mathrm{m}$, $12.5\ \mathrm{pts}/\Delta_{\mathrm{ind}}$), matching the finest resolution of the 3D wedge. The fine-grid quarter-cone required roughly $24\ \mathrm{h}$ on 20 GPU nodes (80 NVIDIA H100 GPUs) to advance to $t = 7\ \mu\mathrm{s}$.
    \item \textbf{Large 3D Quarter-Cone ($1.5 \times 1.5 \times 1.5\ \mathrm{cm}^3$):} Expanded by $3\times$ along every coordinate axis while retaining the $256^3 + 3\ \mathrm{AMR}$ mesh hierarchy ($\Delta x_{\mathrm{finest}} = 7.32\ \mu\mathrm{m}$, $4.26\ \mathrm{pts}/\Delta_{\mathrm{ind}}$) and meridional symmetry boundary conditions to capture the downstream zones missed by the $0.5\ \mathrm{cm}$ domain.
    \item \textbf{3D Full Cone ($3.0 \times 3.0 \times 1.5\ \mathrm{cm}^3$):} Retains the $1.5\ \mathrm{cm}$ axial length proven necessary by the large quarter-cone while spanning the complete $360^\circ$ azimuth to eliminate meridional symmetry planes entirely.
\end{enumerate}

All 3D simulations were executed on 80 NVIDIA H100 GPUs on the Kestrel supercomputing facility at the National Laboratories of the Rockies (NLR). Memory profiling on 80 H100 GPUs indicates that out-of-memory (OOM) limits occur once Level-3 AMR coverage approaches $\sim 15\%$ of the domain, corresponding to roughly $2.25 \times 10^9$ finest cells ($\approx 28.2 \times 10^6$ cells/GPU). Maintaining the large quarter-cone resolution ($\Delta x_{\mathrm{finest}} = 7.32\ \mu\mathrm{m}$, $4.26\ \mathrm{pts}/\Delta_{\mathrm{ind}}$) on the full-cone domain requires a $512 \times 512 \times 256$ base mesh ($\sim 60 \times 10^6$ base cells), which exceeds the 80-GPU memory ceiling as Level-3 AMR develops (Table~\ref{tab:ch7_gpu_scaling}). To remain within a safe memory envelope ($\le 12 \times 10^6$ cells/GPU), the primary 3D full-cone simulation adopts a $384 \times 384 \times 192 + 3\ \mathrm{AMR}$ grid ($\Delta x_{\mathrm{finest}} = 9.76\ \mu\mathrm{m}$, $3.19\ \mathrm{pts}/\Delta_{\mathrm{ind}}$, $11.9 \times 10^6$ cells/GPU at $15\%$ L3 coverage). For direct side-by-side comparison, the 2D wedge, 3D wedge, and 3D full-cone simulations are evaluated at a strictly consistent physical time instant of $t_{\mathrm{end}} = 3.5\ \mu\mathrm{s}$ (just prior to L3 AMR exceeding $15\%$ on the full cone). Based on our prior 2D benchmarks~\cite{Ramachandran2024}, where an ODW requires roughly $12.5\ \mu\mathrm{s}$ to complete asymptotic wave-angle straightening, the $t_{\mathrm{end}} = 3.5\ \mu\mathrm{s}$ comparisons strictly reflect the early-to-intermediate ODW stabilization phase.

\begin{table*}[tp]
\centering
\caption{Memory scaling estimates for the 3D full-cone domain ($3.0 \times 3.0 \times 1.5\ \mathrm{cm}^3$) on 80 NVIDIA H100 GPUs at $15\%$ Level-3 AMR coverage.}
\label{tab:ch7_gpu_scaling}
\small
\begin{tabular}{@{}lccc@{}}
\toprule
\textbf{Base Mesh} & \textbf{L3 Cells/GPU} & \textbf{$\Delta x_{\mathrm{finest}}$ ($\mu\mathrm{m}$)} & \textbf{Pts / $\Delta_{\mathrm{ind}}$} \\
\midrule
$512 \times 512 \times 256$ & $28.2\mathrm{M}$ (OOM) & $7.32$ & $4.26$ \\
$384 \times 384 \times 192$\textsuperscript{a} & $11.9\mathrm{M}$ (Safe) & $9.76$ & $3.19$ \\
$320 \times 320 \times 160$ & $6.9\mathrm{M}$ & $11.72$ & $2.66$ \\
$256 \times 256 \times 128$ & $3.5\mathrm{M}$ & $14.65$ & $2.13$ \\
\bottomrule
\multicolumn{4}{l}{\footnotesize \textsuperscript{a}Selected primary full-cone mesh.}
\end{tabular}
\end{table*}

\section{Results and Discussion}
\label{sec:ch7_results}

Since multiple domains of the cone-induced ODW were tested, the results are first presented for the conical configuration in Sec.~\ref{sec:ch7_cone} followed by the wedge in Sec.~\ref{sec:ch7_wedge}. A systematic quantitative comparison is then presented in Sec.~\ref{sec:ch7_comp_wedge_cone}.
\subsection{Cone-Induced ODW: Domain-Length Requirements, Quarter-Cone vs.\ Full-Cone Structure, and Five-Zone Morphology}
\label{sec:ch7_cone}

To characterize the morphology of the 3D conical ODW and establish the computational domain size needed to capture its full spatial evolution, we examine the $T_{\mathrm{surf}} = 2500\ \mathrm{K}$ temperature iso-surface (which tracks the induction--reaction front~\cite{Ramachandran2024}) across the small quarter-cone, large quarter-cone, and full-cone domains.

\subsubsection{Small Quarter-Cone ($0.5 \times 0.5 \times 0.5\ \mathrm{cm}^3$): Need for a Longer Domain}

\begin{figure*}[tp]
    \centering
    \includegraphics[width=0.80\textwidth,height=0.31\textheight,keepaspectratio]{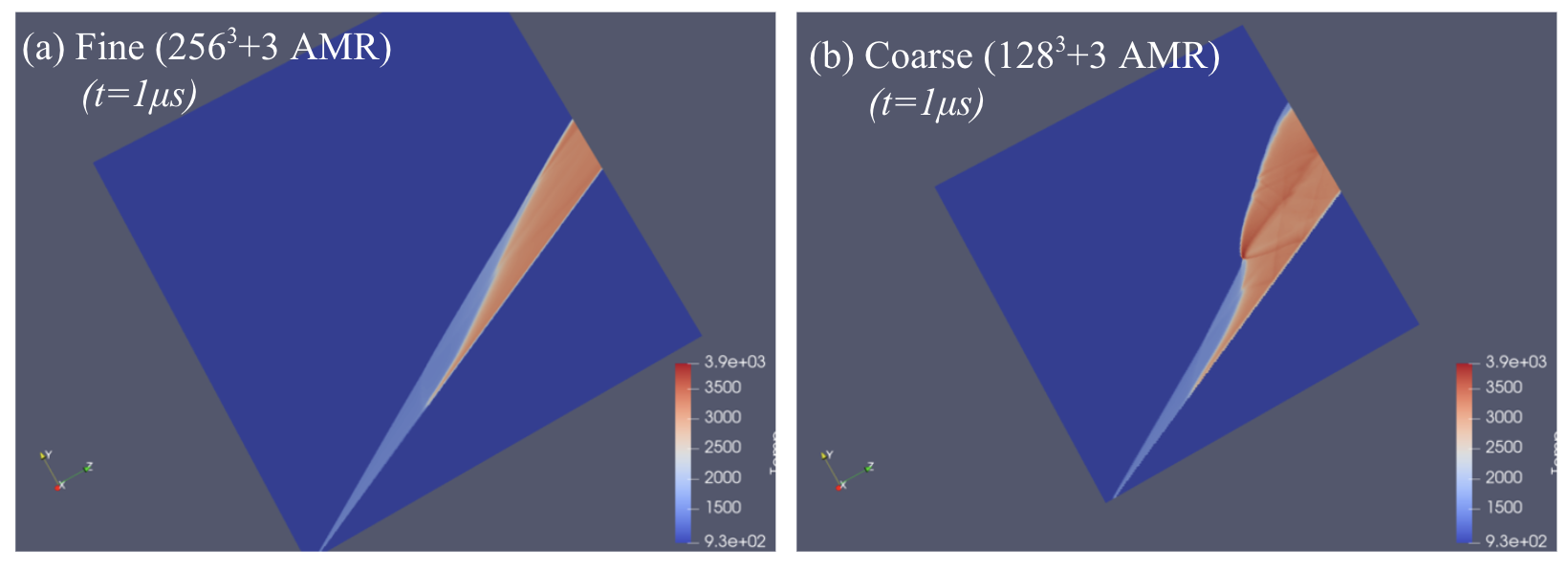}
    \par\medskip
    \includegraphics[width=0.80\textwidth,height=0.31\textheight,keepaspectratio]{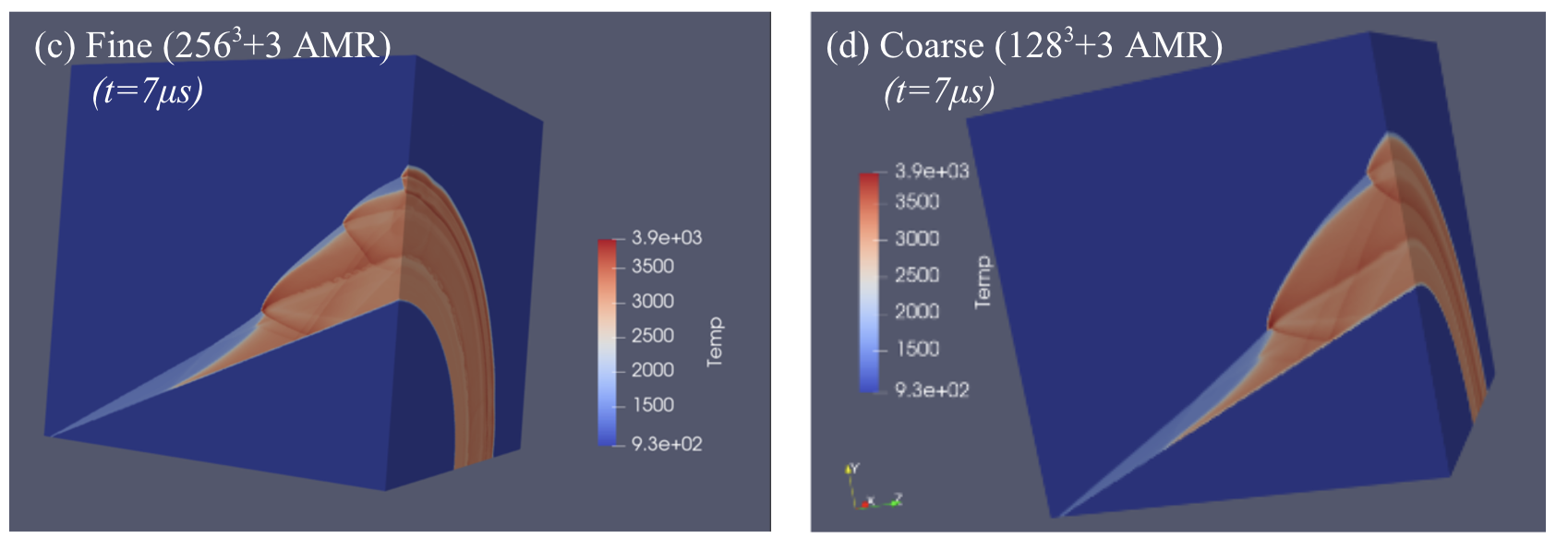}
    \caption{Grid-sensitivity comparison of static temperature contours ($\mathrm{K}$) for the small 3D quarter-cone ($0.5 \times 0.5 \times 0.5\ \mathrm{cm}^3$) simulated on the coarse grid ($128 \times 128 \times 128 + 3\ \mathrm{AMR}$, $\Delta x_{\mathrm{finest}} = 4.88\ \mu\mathrm{m}$, left column) and fine grid ($256 \times 256 \times 256 + 3\ \mathrm{AMR}$, $\Delta x_{\mathrm{finest}} = 2.44\ \mu\mathrm{m}$, right column): (a,~b) early transient development at $t = 1\ \mu\mathrm{s}$, showing that the coarser grid artificially accelerates the initial OSW-to-ODW transition; and (c,~d) quasi-steady state, demonstrating grid convergence to the same macroscopic conical ODW morphology (Zone~A attached OSW, abrupt MWP transition, ROSW/KHI shear layer, and Zone~B smooth ZND-ODW front).}
    \label{fig:ch7_grid_dep_quarter_cone}
\end{figure*}

We begin with the small quarter-cone domain ($0.5 \times 0.5 \times 0.5\ \mathrm{cm}^3$), which matches the $0.5\ \mathrm{cm}$ axial length of the 3D wedge. Comparing the coarse ($128^3 + 3\ \mathrm{AMR}$, $\Delta x_{\mathrm{finest}} = 4.88\ \mu\mathrm{m}$) and fine ($256^3 + 3\ \mathrm{AMR}$, $\Delta x_{\mathrm{finest}} = 2.44\ \mu\mathrm{m}$) meshes at identical intermediate instants ($t = 1.0\ \mu\mathrm{s}$) in Fig.~\ref{fig:ch7_grid_dep_quarter_cone} (a)-(b) indicates that the coarser mesh artificially accelerates the early transient transition process; nevertheless, both grids converge to the exact same quasi-steady ODW structure as seen in Fig.~\ref{fig:ch7_grid_dep_quarter_cone}(c)-(d), confirming that resolutions on the order of $5\text{--}10\ \mu\mathrm{m}$ are adequate to capture the macroscopic conical wave morphology on much larger domains.

\begin{figure*}[tp]
    \centering
    \includegraphics[width=0.95\textwidth,height=0.78\textheight,keepaspectratio]{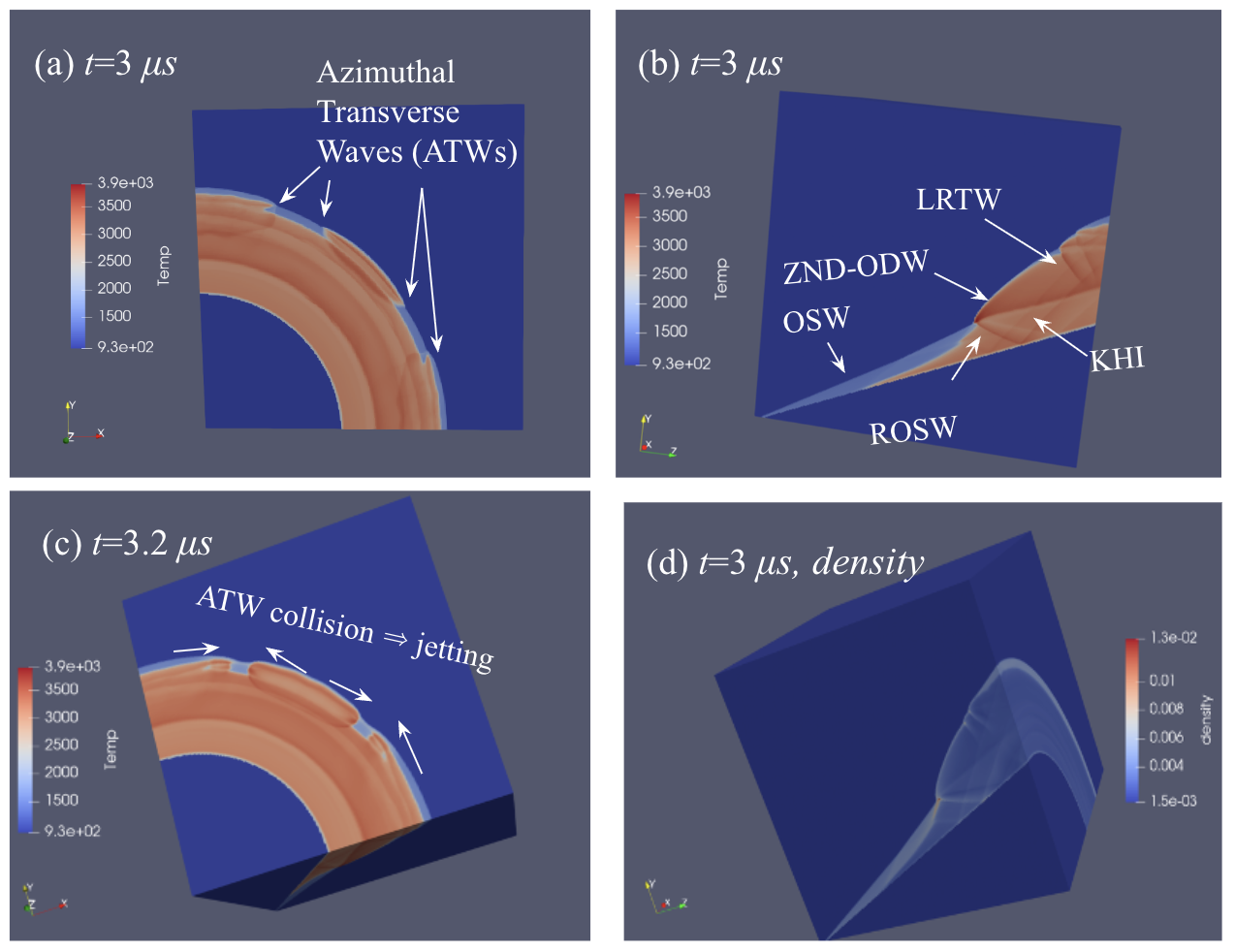}
    \caption{Intermediate transient static temperature contours ($\mathrm{K}$) of the small 3D quarter-cone ($0.5 \times 0.5 \times 0.5\ \mathrm{cm}^3$) highlighting three-dimensional transverse wave dynamics and radial jetting: (a) back-side axial view revealing azimuthal transverse waves (ATWs) propagating circumferentially along the conical front; (b)-(d) 3D annotated side views of temperature and density contours showing the transient left-running transverse wave (LRTW) and resolving the attached Oblique Shock Wave (OSW), Multi-Wave Point (MWP), Reflected Oblique Shock Wave (ROSW), Kelvin Helmholtz Instability (KHI)-shear layer, smooth ZND-ODW, pseudo-cells, and LRTW.; (c) magnified view illustrating ATW collision-induced jetting directed along the radial direction;}
    \label{fig:ch7_quarter_cone_intermediate}
\end{figure*}

Examining intermediate transient instants of the small quarter-cone simulation prior to quasi-steady stabilization reveals distinct three-dimensional wave interactions and early signatures of the detonation microjetting phenomenon~\cite{Ramachandran2024}. For a brief transient period, the 3D side view in Fig.~\ref{fig:ch7_quarter_cone_intermediate}(b) displays the conventional left-running transverse wave (LRTW) propagating along the detonation front; however, the corresponding back-side axial view in Fig.~\ref{fig:ch7_quarter_cone_intermediate}(a) uncovers a distinctly three-dimensional counterpart: the azimuthal transverse wave (ATW) traveling circumferentially across the curved conical front. As highlighted in the magnified view of Fig.~\ref{fig:ch7_quarter_cone_intermediate}(c), collisions between these ATWs induce localized high-temperature jetting directed radially outward from the detonation surface, representing a three-dimensional conical manifestation of transverse-wave-driven microjetting~\cite{Ramachandran2024}. The annotated side view in Fig.~\ref{fig:ch7_quarter_cone_intermediate}(d) further delineates the complete set of coexisting macroscopic and transient features at this instant, clearly resolving the attached OSW, the abrupt Multi-Wave Point (MWP) transition, the Reflected Oblique Shock Wave (ROSW), the trailing Kelvin--Helmholtz Instability (KHI) shear layer, the smooth ZND-ODW region, nascent pseudo-cells, and the transient LRTW.

\begin{figure*}[tp]
    \centering
    \includegraphics[width=\textwidth,height=0.78\textheight,keepaspectratio]{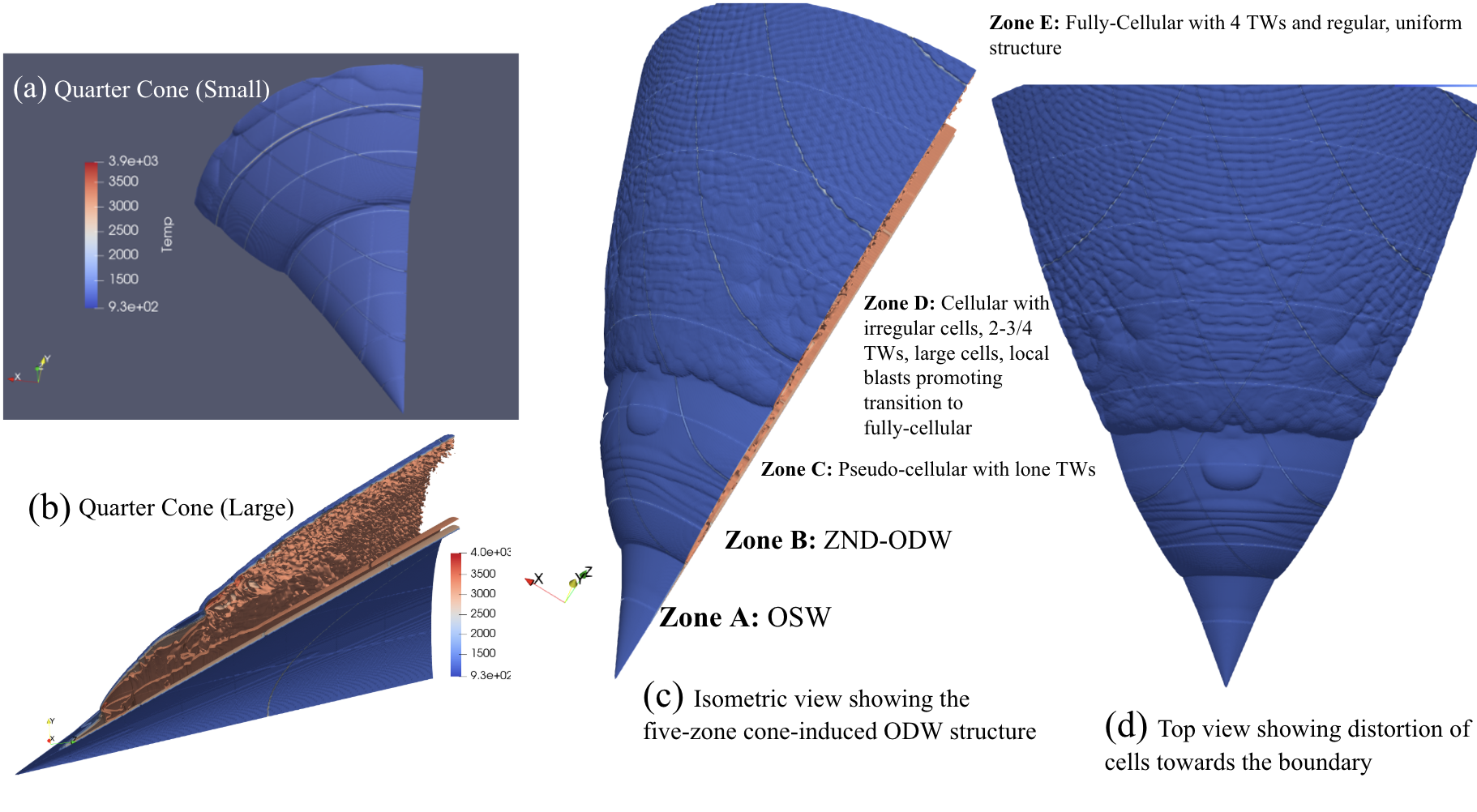}
    \caption{Comparison of 3D quarter-cone ODW morphology ($T = 2500\ \mathrm{K}$ iso-surfaces) showing the impact of domain size: (a) small quarter-cone ($0.5 \times 0.5 \times 0.5\ \mathrm{cm}^3$, fine $2.44\ \mu\mathrm{m}$ and coarse $4.88\ \mu\mathrm{m}$ grids) capturing only Zones~A--B and nascent pseudo-cells; (b) large quarter-cone ($1.5 \times 1.5 \times 1.5\ \mathrm{cm}^3$, $7.32\ \mu\mathrm{m}$) revealing all five zones (Zones~A--E); and (c) close-up and top views of Zones~D and~E in the large quarter-cone highlighting symmetry-plane cell distortion (diamond cells near symmetry walls vs.\ square cells along the centerline) and the artificial Zone~C bulge.}
    \label{fig:ch7_quarter_cones}
\end{figure*}

Crucially, the small quarter-cone reveals why a wedge-sized domain is fundamentally insufficient for a conical ODW. Although the conical front retains an abrupt OSW-to-ODW transition characterized by a sharp deflection at the Multi-Wave Point (MWP), a Reflected Oblique Shock Wave (ROSW), and a trailing Kelvin--Helmholtz Instability (KHI) shear layer, azimuthal expansion relief over the curved cone delays ignition markedly. Consequently, the attached OSW (Zone~A) alone spans $0.36\ \mathrm{cm}$ along the shock surface at a shallow angle of $7.2^\circ$ relative to the cone wall, followed by a $0.27\ \mathrm{cm}$ smooth ZND-like ODW front (Zone~B) stabilized at $14.3^\circ$. By the time the front reaches the outflow boundary of the $0.5\ \mathrm{cm}$ axial box, at most two nascent pseudo-cells appear near the exit; the steady-state front remains essentially axisymmetric with negligible cellular development as shown in Fig.~\ref{fig:ch7_quarter_cones}(a). Thus, the $0.5\ \mathrm{cm}$ domain captures only Zones~A and~B, proving that a substantially longer domain is required to resolve the downstream cellular regimes of a 3D conical ODW.

\subsubsection{Large Quarter-Cone ($1.5 \times 1.5 \times 1.5\ \mathrm{cm}^3$): Emergence of Five Zones and Symmetry-Boundary Artifacts}

\begin{figure*}[tp]
    \centering
    \includegraphics[width=\textwidth,height=0.78\textheight,keepaspectratio]{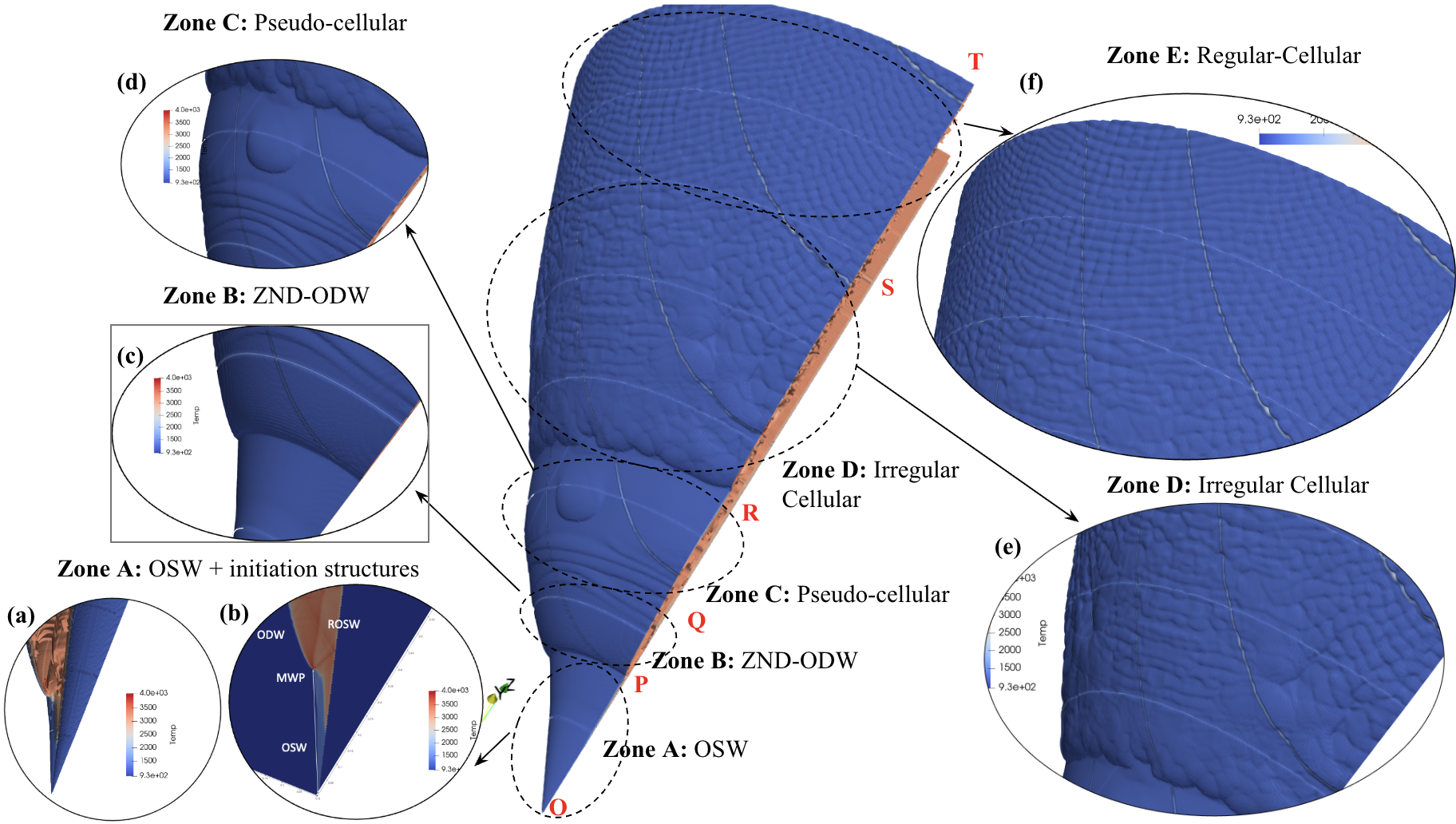} 
    \caption{Three-dimensional oblique detonation wave (ODW) surface morphology for the large quarter-cone configuration ($1.5 \times 1.5 \times 1.5\ \mathrm{cm}^3$, $256^3 + 3\ \mathrm{AMR}$ levels, $\Delta x_{\mathrm{finest}} = 7.32\ \mu\mathrm{m}$) at a $24^\circ$ cone half-angle, illustrating the complete five-zone streamwise evolution from the cone apex downstream: smooth oblique shock wave (Zone~A: OSW), laminar ZND-like detonation (Zone~B: ZND-ODW), pseudo-cellular front with lone transverse waves (Zone~C), irregular cellular detonation (Zone~D), and regular fully cellular detonation (Zone~E). The zoomed insets on the left highlight key local flow structures: the upper-left inset details the abrupt OSW-to-ODW transition on the symmetry plane, resolving the multi-wave point (MWP), reflected oblique shock wave (ROSW), and Kelvin--Helmholtz instability (KHI) shear-layer roll-ups; the middle-left inset magnifies the highly irregular, large, and incomplete cells in Zone~D bounded by two to three transverse wave families; and the lower-left inset resolves the finer, fully cellular four-transverse-wave network in Zone~E, including the azimuthal transition from square-shaped cells near the centerline to diamond-shaped cells adjacent to the symmetry boundaries.}
    \label{fig:ch7_qcone_large_zones}
\end{figure*}

Tripling the computational domain in every direction to $1.5 \times 1.5 \times 1.5\ \mathrm{cm}^3$ ($256^3 + 3\ \mathrm{AMR}$, $\Delta x_{\mathrm{finest}} = 7.32\ \mu\mathrm{m}$, $4.26\ \mathrm{pts}/\Delta_{\mathrm{ind}}$) moves the outflow far downstream of the MWP and exposes a complete \textbf{five-zone spatial hierarchy (Zones~A--E)} along the conical ODW front, as seen in Figs.~\ref{fig:ch7_quarter_cones}(b)--(d) and~\ref{fig:ch7_qcone_large_zones} (zoomed insets (a)-(f)):
\begin{itemize}
    \item \textbf{Zone~A (OSW, $\approx0.36\ \mathrm{cm}$):} An attached conical oblique shock enclosing an unreacted induction layer. The OSW length ($0.35\text{--}0.36\ \mathrm{cm}$) agrees closely with the small quarter-cone simulations. As detailed in the zoomed inset Fig.~\ref{fig:ch7_qcone_large_zones}(a), an abrupt OSW-to-ODW transition is retained despite weaker post-shock compression from conical relief, resolving a distinct MWP, an ROSW propagating toward the cone surface and interacting with the growing boundary layer, and KHI roll-ups along the post-MWP slip line that seed downstream vortical disturbances (Fig.~\ref{fig:ch7_qcone_large_zones}(b)).
    \item \textbf{Zone~B (Smooth ZND-ODW, $\approx0.23\ \mathrm{cm}$):} Immediately downstream of the MWP, a smooth, axisymmetric ZND-like detonation front with a uniform induction zone devoid of cellular corrugations (Fig.~\ref{fig:ch7_qcone_large_zones}(c)).
    \item \textbf{Zone~C (Pseudo-cellular, $\approx0.30\ \mathrm{cm}$):} A structured pseudo-cellular regime characterized by lone left-running transverse waves, mild azimuthal induction-zone distortions, and an average pseudo-cell spacing of $\approx 0.033\ \mathrm{cm}$ ($0.33\ \mathrm{mm}$, Fig.~\ref{fig:ch7_qcone_large_zones}(d)).
    \item \textbf{Zone~D (Irregular cellular, $\approx0.43\ \mathrm{cm}$):} A highly irregular 3D cellular zone (middle-left inset of Fig.~\ref{fig:ch7_qcone_large_zones}) populated by localized blast-like disturbances and large, uneven, ``incomplete'' cells bounded by transverse waves along only two or three of the four possible directions, exhibiting strong azimuthal variation (Fig.~\ref{fig:ch7_qcone_large_zones}(e)). The reduced post-shock compression caused by conical curvature lowers local chemical reactivity, yielding irregular cellular patterns reminiscent of high-activation-energy mixtures in 2D as counter-propagating clockwise and counter-clockwise azimuthal transverse waves (ATWs) collide and spin across the conical surface.
    \item \textbf{Zone~E (Regular cellular, $\approx 0.46\ \mathrm{cm}$):} Farther downstream, the irregular pockets relax into a noticeably finer, more uniform 3D cellular mosaic formed by four intersecting transverse wave families ( Fig.~\ref{fig:ch7_qcone_large_zones}(f)). Along the bulk centerline (away from the symmetry boundaries), cells exhibit an average azimuthal width of $\approx 0.033\ \mathrm{cm}$ ($0.33\ \mathrm{mm}$) and an axial length of $\approx 0.023\ \mathrm{cm}$ ($0.23\ \mathrm{mm}$).
\end{itemize}

Despite resolving all five zones, close inspection of the large quarter-cone exposes two clear numerical artifacts caused by imposing symmetry boundary conditions along the orthogonal meridional cut-planes. First, because symmetry boundaries reflect azimuthally propagating transverse waves specularly like rigid slip walls, the large quarter-cone behaves as a confined $90^\circ$ sector rather than an unconfined full cone. As a result, cells in Zone~E distort systematically with azimuth---appearing square along the quarter-cone centerline but skewed into diamond shapes near the symmetry walls (lower-left inset of Fig.~\ref{fig:ch7_qcone_large_zones}), where the azimuthal cell width varies widely ($0.021\text{--}0.040\ \mathrm{cm}$ vs.\ axial $0.021\text{--}0.024\ \mathrm{cm}$). This aspect is further clarified by the top view of the ODW surface in Fig.~\ref{fig:ch7_quarter_cones}(d). Second, an unphysical local decoupling bulge develops near Zone~C and intensifies downstream (Fig.~\ref{fig:ch7_quarter_cones}(c)--(d)), exacerbated by both symmetry-boundary reflections and Cartesian mesh-aliasing along non-grid-aligned ($45^\circ$) azimuths and accompanied by numerical instability (negative species mass fractions) at late times. These artifacts directly motivate simulating the full $360^\circ$ conical geometry, which is the focus of the next subsection.
\subsubsection{Full Cone ($3.0 \times 3.0 \times 1.5\ \mathrm{cm}^3$): Confirmation of Five Zones Without Symmetry Confinement}

\begin{figure*}[tp]
    \centering
    \subfloat[Front view (Zones~A--E)]{%
        \includegraphics[width=0.49\textwidth,height=0.78\textheight,keepaspectratio]{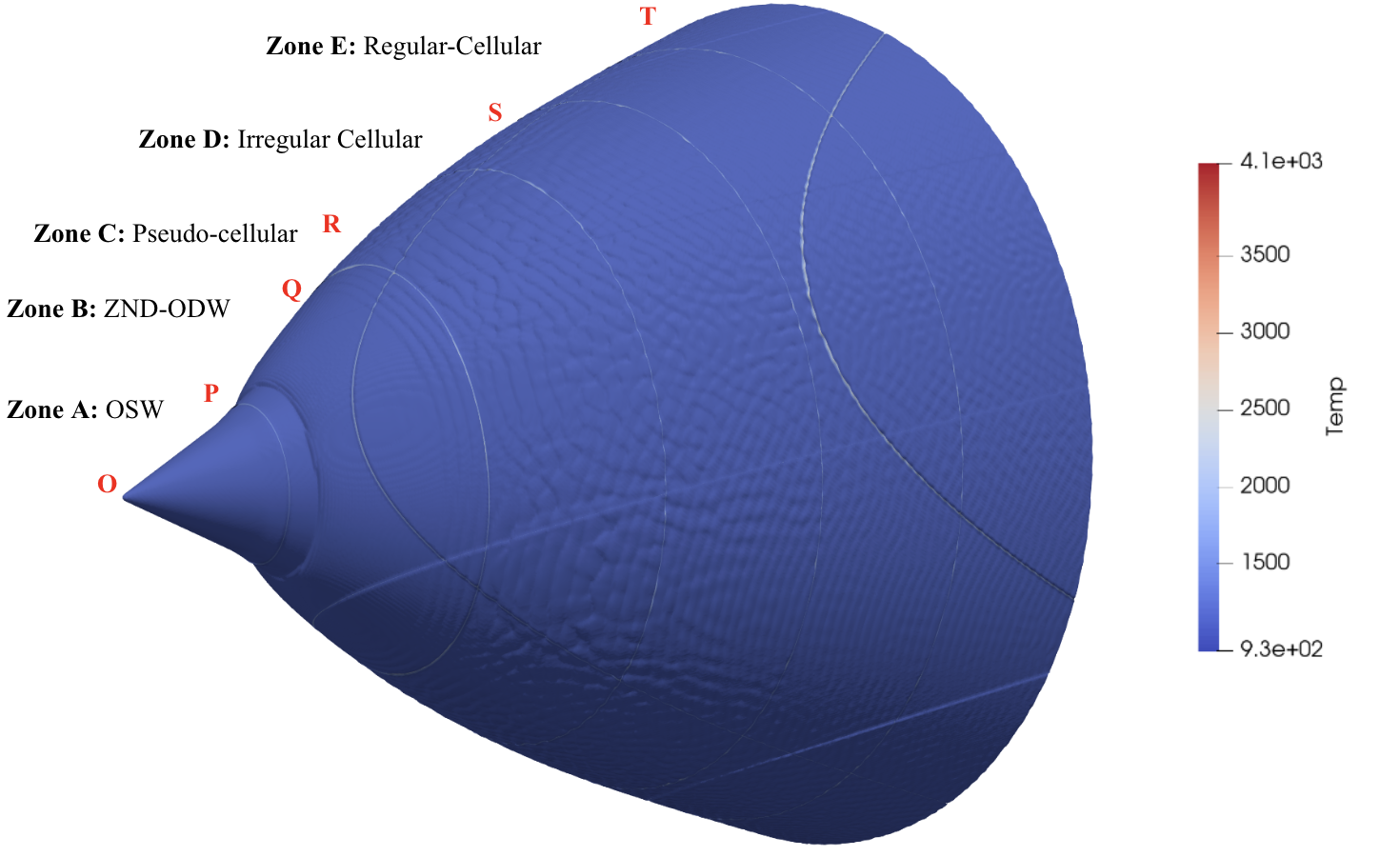}%
        \label{fig:ch7_full_cone_zones}%
    }\hfill
    \subfloat[Opposite-side view]{%
        \includegraphics[width=0.49\textwidth,height=0.78\textheight,keepaspectratio]{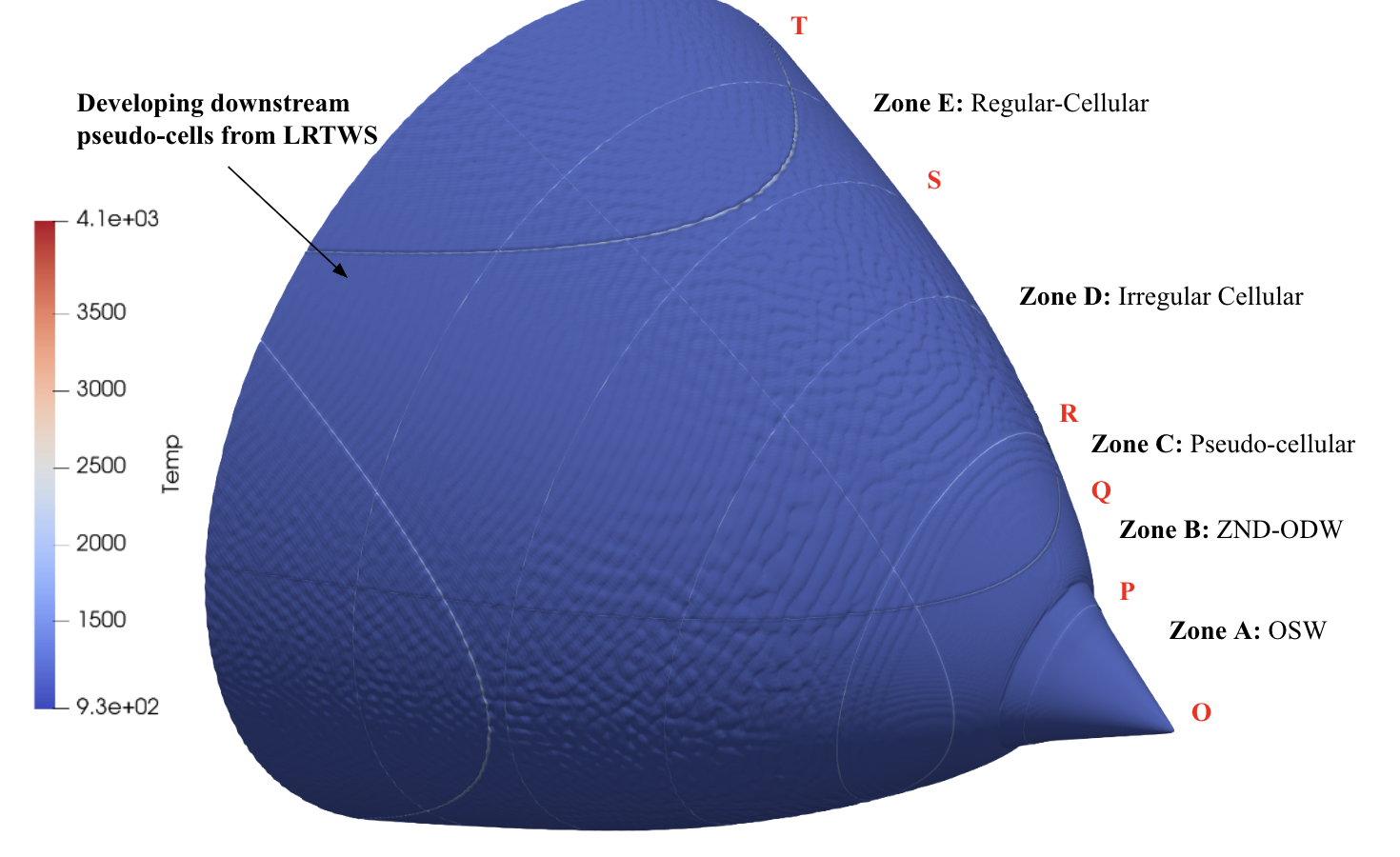}%
        \label{fig:ch7_full_cone_otherside}%
    }
    \caption{Three-dimensional temperature-colored iso-surface visualization of the 3D full-cone ODW ($3.0 \times 3.0 \times 1.5\ \mathrm{cm}^3$, $\Delta x_{\mathrm{finest}} = 9.76\ \mu\mathrm{m}$) at $t = 3.5\ \mu\mathrm{s}$, illustrating the five-zone spatial hierarchy (Zones~A--E, demarcated sequentially by points O--P--Q--R--S--T):
    (a)~primary view highlighting the streamwise progression from the smooth, axisymmetric OSW (Zone~A) and ZND-like ODW (Zone~B), through the onset of pseudo-cellular corrugations (Zone~C) and irregular cellular structures (Zone~D), to the finer, regular cellular front (Zone~E); and
    (b)~opposite azimuthal view highlighting the circumferential variation of the cellular morphology and the downstream development of pseudo-cells associated with the LRTWs in the absence of meridional symmetry confinement.}
    \label{fig:ch7_full_cone}
\end{figure*}

Extending the computational domain laterally to the \textbf{3D full-cone} configuration ($3.0 \times 3.0 \times 1.5\ \mathrm{cm}^3$, $384 \times 384 \times 192 + 3\ \mathrm{AMR}$, $\Delta x_{\mathrm{finest}} = 9.76\ \mu\mathrm{m}$, evaluated at $t_{\mathrm{end}} = 3.5\ \mu\mathrm{s}$) eliminates the meridional symmetry planes entirely, allowing the transverse wave structures to develop and propagate freely around the entire circumference of the conical ODW front. As shown in Fig.~\ref{fig:ch7_full_cone}, removing these artificial boundaries suppresses both major quarter-cone artifacts: the unphysical Zone~C decoupling bulge disappears and the near-wall diamond cell skewness vanishes, leaving only minor Cartesian grid-aliasing ripples along the $45^\circ$ diagonal azimuths where the circular shock front crosses the rectilinear mesh obliquely (whereas the grid-aligned $0^\circ$ and $90^\circ$ azimuths remain comparatively smooth).

The complete three-dimensional reconstruction in Fig.~\ref{fig:ch7_full_cone_zones} reveals a progressive departure from the initially smooth, axisymmetric conical shock surface toward an increasingly corrugated detonation front downstream. The surface immediately surrounding the cone apex (point~O) remains essentially featureless, with a discernible change in the inclination of the conical wave surface at point~P marking the OSW-to-ODW transition. The first appreciable surface corrugations emerge beyond the smooth ZND-like ODW region, initially appearing as relatively elongated and weakly organized structures before developing into pronounced cellular pockets farther downstream. Beyond point~S, the surface morphology becomes considerably finer and more spatially organized, exhibiting closely spaced, intersecting corrugations characteristic of the regular cellular regime.

An important feature of the full-cone configuration is the ability to visualize the circumferential continuity of these structures without interruption by the meridional symmetry boundaries. Comparing the two azimuthal perspectives in Figs.~\ref{fig:ch7_full_cone_zones} and~\ref{fig:ch7_full_cone_otherside} reveals that the onset and organization of cellularity are not entirely uniform around the circumference at $t = 3.5\ \mu\mathrm{s}$. In particular, the opposite-side view (Fig.~\ref{fig:ch7_full_cone_otherside}) captures the downstream development of relatively elongated pseudo-cells associated with the LRTWs, adjacent to regions exhibiting a substantially more developed cellular morphology. The coexistence of these structures at comparable streamwise locations indicates that the transition between successive cellular regimes is circumferentially non-uniform, rather than occurring simultaneously along a perfectly axisymmetric transition line.

\begin{figure*}[tp]
    \centering

    \includegraphics[width=0.98\textwidth,height=0.31\textheight,keepaspectratio]{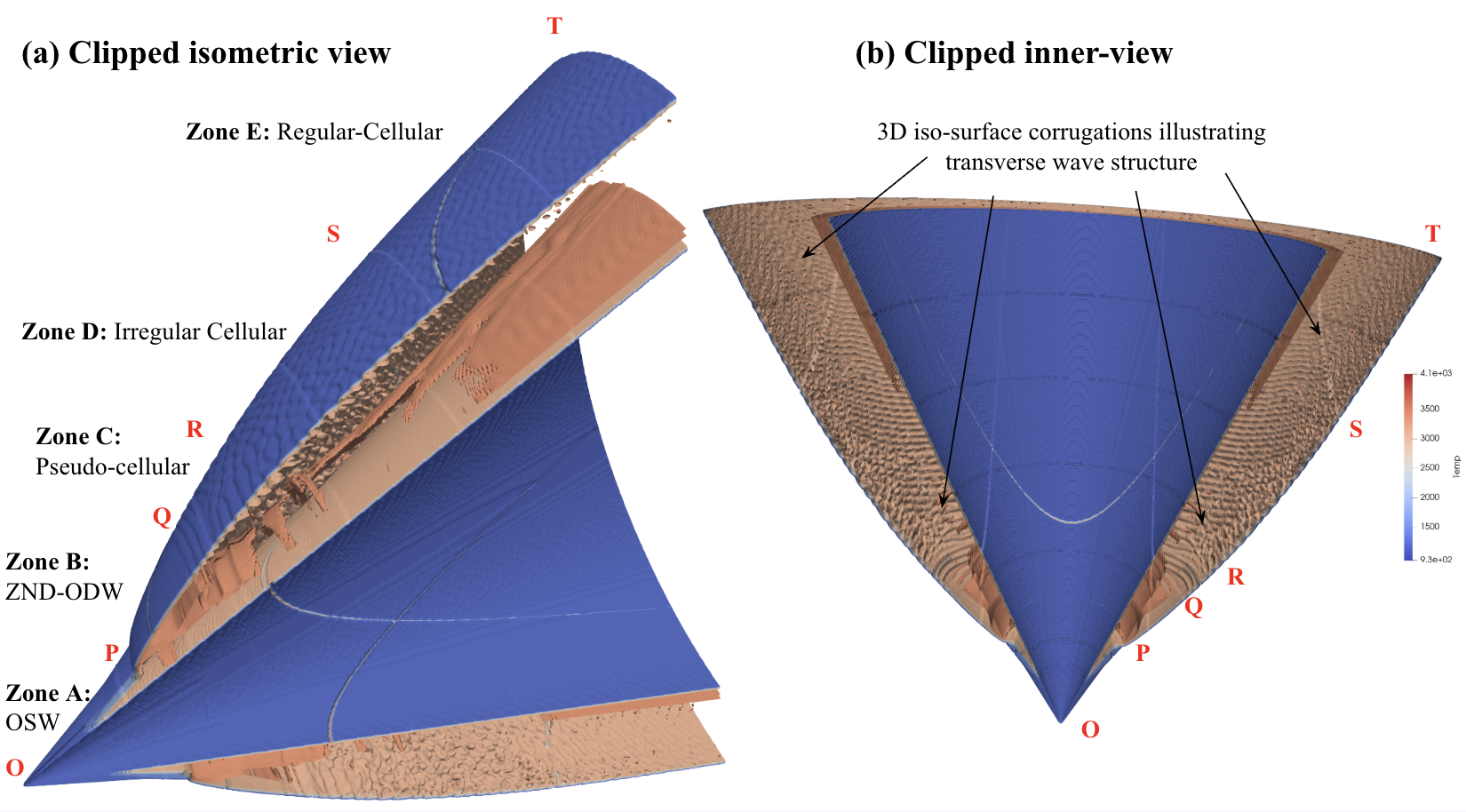}

    \par\vspace{0.3cm}

    \setcounter{subfigure}{2}
    \subfloat[Two-dimensional temperature projection]{%
        \includegraphics[width=0.65\textwidth,height=0.31\textheight,keepaspectratio]{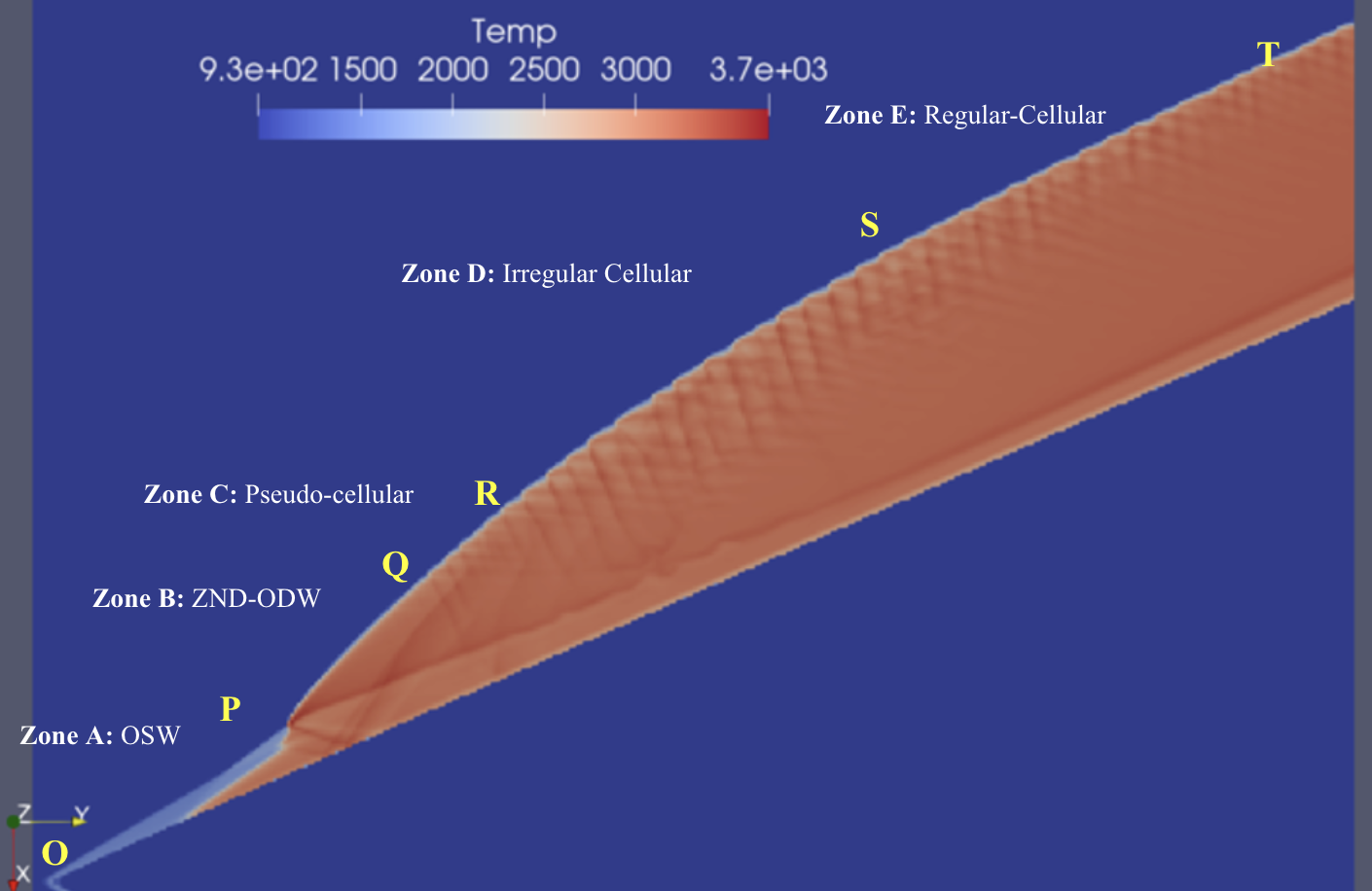}%
        \label{fig:ch7_full_cone_2d_projection}%
    }

    \caption{Internal three-dimensional structure and two-dimensional temperature projection of the full-cone ODW ($3.0 \times 3.0 \times 1.5\ \mathrm{cm}^3$, $\Delta x_{\mathrm{finest}} = 9.76\ \mu\mathrm{m}$) at $t = 3.5\ \mu\mathrm{s}$:
    (a)~clipped isometric view exposing the internal shock-to-detonation transition, the induction and reaction-layer morphology, and the progressive development of three-dimensional cellular corrugations across Zones~A--E;
    (b)~clipped inner view highlighting the corrugated internal iso-surfaces on either side of the central conical surface, illustrating the three-dimensional transverse wave structure and its downstream evolution; and
    (c)~two-dimensional temperature projection highlighting the relatively low-temperature shocked layer in Zone~A, the abrupt transition to the high-temperature reacting region near point~P, and the progressive development of transverse-wave-associated temperature striations across the pseudo-cellular, irregular cellular, and regular cellular regimes (Zones~C--E).
    The five zones are demarcated consistently by points O--P--Q--R--S--T across all three views.}
    \label{fig:ch7_full_cone_clipped}
\end{figure*}

While the external surface visualizations in Fig.~\ref{fig:ch7_full_cone} primarily illustrate the manifestation of cellular structures on the conical wave front, the clipped views and temperature projection in Fig.~\ref{fig:ch7_full_cone_clipped} provide complementary insight into their internal three-dimensional morphology and associated temperature variations. The clipped isometric view (Fig.~\ref{fig:ch7_full_cone_clipped}(a)) exposes the spatial separation between the outer, relatively low-temperature surface and the underlying high-temperature reacting region, allowing the evolution of the internal shock--induction--reaction structure to be examined along the streamwise direction. Near the cone apex, the exposed layers remain comparatively smooth and organized. Farther downstream, the internal surfaces exhibit increasingly pronounced corrugations, localized protrusions, and irregular pockets coinciding with the onset and subsequent development of cellularity along the external ODW front.

The clipped inner view (Fig.~\ref{fig:ch7_full_cone_clipped}(b)) further emphasizes the three-dimensional nature of the transverse wave structures. In contrast to the comparatively smooth central conical surface, the exposed high-temperature surfaces on either side exhibit pronounced, spatially distributed corrugations, as indicated by the arrows. These corrugations are particularly prominent along the exposed peripheral regions of the conical ODW, where elongated and approximately parallel structures progressively give way to more intricate, intersecting patterns. The coexistence of locally ordered and irregular corrugations within the internal surfaces is consistent with the circumferential non-uniformity observed in the external surface visualizations. These internal features demonstrate that the cellular morphology observed on the external ODW surface is accompanied by substantial three-dimensional deformation of the underlying reacting flow structure, rather than being restricted to the leading wave front alone.

The two-dimensional temperature projection in Fig.~\ref{fig:ch7_full_cone_clipped}(c) provides a complementary representation of the five-zone development in terms of the thermal structure of the shocked and reacting flow. The relatively low-temperature shocked layer emanating from the cone apex (point~O) is clearly distinguishable from the high-temperature reacting region farther downstream. A gradual increase in temperature within the shocked layer precedes the abrupt OSW-to-ODW transition near point~P, where the pronounced change in the inclination of the leading wave front is accompanied by the establishment of a substantially higher-temperature region behind the ODW. Immediately downstream of the transition, the temperature field remains comparatively smooth within Zone~B, consistent with the ZND-like morphology observed in the three-dimensional surface visualizations.

Beyond point~Q, weak temperature striations become discernible behind the leading ODW front, preceding the development of the more pronounced and irregularly intersecting temperature structures observed between points~R and~S. These striations extend obliquely from the leading detonation front into the post-detonation region, illustrating the spatial extent of the thermal disturbances associated with the cellular transverse wave structures. Farther downstream, beyond point~S, the temperature striations become finer and more regularly distributed, consistent with the reduction in characteristic cell spacing observed in the external three-dimensional surface visualizations. Notably, throughout the cellular regimes, the strongest temperature variations remain concentrated within the region adjacent to the leading ODW front, whereas the temperature field farther behind the front is comparatively uniform. The temperature projection thus establishes a qualitative correspondence between the external wave-front corrugations, the internal three-dimensional iso-surface morphology, and the spatial distribution of temperature disturbances in the underlying reacting flow.

Consistent with the large quarter-cone results, the full-cone surface views in Figs.~\ref{fig:ch7_full_cone_zones} and~\ref{fig:ch7_full_cone_otherside}, together with the clipped views and temperature projection in Fig.~\ref{fig:ch7_full_cone_clipped}, confirm the complete \textbf{five-zone morphology (Zones~A--E)} along the conical ODW front, demarcated sequentially by points O--P--Q--R--S--T:

\begin{itemize}
    \item \textbf{Zone~A (O--P, $0.33\ \mathrm{cm}$):} 
    An attached conical OSW with surface length $L_{\mathrm{OSW}} = 0.32\ \mathrm{cm}$ at an angle of $9.4^\circ$ relative to the cone wall, enclosing an azimuthally uniform, unreacted induction layer ($T \approx 1500\text{--}1670\ \mathrm{K}$). As evident from both external surface perspectives, the OSW exhibits a smooth, nearly featureless conical morphology extending from the cone apex (point~O) to the shock-to-detonation transition (point~P), without appreciable transverse wave corrugations. The temperature projection in Fig.~\ref{fig:ch7_full_cone_clipped}(c) clearly distinguishes the relatively low-temperature shocked layer from the high-temperature reacting region farther downstream, additionally illustrating the gradual thermal development preceding the abrupt transition near point~P. The clipped isometric view similarly reveals the relatively smooth internal layer structure within this upstream region.

    \item \textbf{Zone~B (P--Q, $\approx0.26\ \mathrm{cm}$):} 
    A smooth, axisymmetric ZND-like ODW front immediately downstream of the abrupt MWP transition, stabilized at an ODW angle of $10.0^\circ$ at $t = 3.5\ \mu\mathrm{s}$. The transition near point~P is manifested as a discernible change in the inclination of the conical wave surface, clearly visible from both external azimuthal perspectives and the two-dimensional temperature projection. Despite the establishment of the ODW, the leading wave front remains comparatively smooth over this region, without the pronounced cellular indentations characteristic of the subsequent zones. The relatively smooth high-temperature region immediately behind the ODW in Fig.~\ref{fig:ch7_full_cone_clipped}(c), together with the organized internal reaction-layer morphology in the clipped isometric view, further corroborates the predominantly ZND-like nature of the detonation structure prior to the development of appreciable transverse wave instabilities.

    \item \textbf{Zone~C (Q--R, $\approx0.14\ \mathrm{cm}$):} 
    A pseudo-cellular region exhibiting a pseudo-cell spacing of $0.03 \pm 0.01\ \mathrm{cm}$ and mild azimuthal undulations along the induction-zone boundary, free of the localized decoupling bulge observed in the quarter-cone domain. The onset of pseudo-cellularity is manifested through the appearance of elongated, weakly intersecting surface corrugations, distinguishable from both the smooth ZND-like structure upstream and the more pronounced cellular pockets downstream. Correspondingly, the temperature projection reveals the emergence of weak temperature striations immediately behind the leading ODW front, indicating the initial departure from the comparatively uniform post-detonation thermal structure of Zone~B. The opposite-side view in Fig.~\ref{fig:ch7_full_cone_otherside} additionally highlights the downstream development of pseudo-cells associated with the LRTWs, illustrating that pseudo-cellular structures can persist locally beyond the nominal Zone~C boundary as the cellular morphology continues to develop circumferentially.

    \item \textbf{Zone~D (R--S, $\approx0.54\ \mathrm{cm}$):} 
    An irregular cellular zone populated by large, well-resolved cellular pockets, exhibiting appreciable variations in their size, orientation, and spatial distribution. In contrast to the elongated pseudo-cellular structures of Zone~C, the surface corrugations within Zone~D form a more intricate and irregular network of localized cellular indentations and intersecting structures. The clipped isometric view (Fig.~\ref{fig:ch7_full_cone_clipped}(a)) additionally exposes pronounced irregularities and localized protrusions within the underlying reacting region, while the clipped inner view (Fig.~\ref{fig:ch7_full_cone_clipped}(b)) illustrates the corresponding three-dimensional transverse wave corrugations.

    The internal thermal signature of this irregular cellular regime is particularly evident in the temperature projection (Fig.~\ref{fig:ch7_full_cone_clipped}(c)), where pronounced, obliquely oriented temperature striations extend from the corrugated leading ODW front into the post-detonation region. The non-uniform spacing, orientation, and intersection of these striations are consistent with the irregular cellular morphology observed on the external iso-surfaces. The temperature disturbances are appreciably more pronounced than those observed within the preceding pseudo-cellular region, reflecting the increased complexity of the underlying transverse wave structure.

    Comparing opposite sides of the cone in Figs.~\ref{fig:ch7_full_cone_zones} and~\ref{fig:ch7_full_cone_otherside} (as well as orthogonal $x$-normal and $y$-normal meridional slices) shows that azimuthal non-uniformities persist at $t = 3.4\text{--}3.5\ \mu\mathrm{s}$ as cellular patches continue to spread around the circumference. Consequently, regions exhibiting developed irregular cellularity coexist azimuthally with neighboring regions exhibiting less-developed pseudo-cellular structures.

    \item \textbf{Zone~E (S--T, $\approx0.58\ \mathrm{cm}$):} 
    A far-downstream regular cellular region characterized by smaller, more uniformly distributed cells ($0.02 \pm 0.01\ \mathrm{cm}$) around the entire $360^\circ$ circumference. Relative to the large, irregular cellular pockets observed in Zone~D, the external ODW surface in Zone~E exhibits a considerably finer network of closely spaced and more regularly intersecting corrugations (Figs.~\ref{fig:ch7_full_cone_zones} and~\ref{fig:ch7_full_cone_otherside}). This increased spatial organization is also evident in the exposed high-temperature internal surfaces of the clipped inner view (Fig.~\ref{fig:ch7_full_cone_clipped}(b)), where relatively repetitive corrugation patterns extend toward the downstream boundary of the computational domain.

    A corresponding reduction in the characteristic spacing and prominence of the temperature striations is observed in the two-dimensional temperature projection beyond point~S. Compared with the larger and more irregularly distributed temperature disturbances within Zone~D, the disturbances within Zone~E exhibit a finer and comparatively more organized spatial distribution, superimposed upon the otherwise relatively uniform high-temperature post-detonation region. This correspondence between the external surface corrugations, internal iso-surface structures, and temperature striations further supports the morphological distinction between the irregular and regular cellular regimes. The regular cellular morphology persists across the different azimuthal perspectives, without the localized cell skewness previously encountered near the meridional symmetry planes.
\end{itemize}

Cross-sectional axial temperature contours from $z = 0.10\ \mathrm{cm}$ to $1.40\ \mathrm{cm}$ further corroborate this five-zone progression: Zones~A ($z = 0.10, 0.25\ \mathrm{cm}$) and~B ($z = 0.40\ \mathrm{cm}$) remain completely axisymmetric, Zone~C ($z = 0.60\ \mathrm{cm}$) develops mild azimuthal distortions, Zone~D ($z = 0.75, 1.25\ \mathrm{cm}$) exhibits dense irregular cellular indentations, and Zone~E ($z = 1.40\ \mathrm{cm}$) relaxes to a finer, more regular azimuthal wave spacing. Together with the two-dimensional temperature projection, these cross-sectional contours provide complementary representations of the streamwise and circumferential development of the cellular structures, respectively.

The combined external and internal three-dimensional visualizations and temperature projection thus reveal three complementary aspects of the conical ODW development: (i)~the streamwise evolution from an initially axisymmetric shock--detonation structure toward increasingly complex and subsequently more regular cellular morphology; (ii)~the circumferential development of these cellular structures through azimuthally non-uniform intermediate states; and (iii)~the manifestation of the cellular transverse wave structures within the post-detonation temperature field. In particular, the correspondence between the characteristic external surface corrugations, the internal three-dimensional iso-surface morphology, and the temperature striations across Zones~C--E indicates that the five-zone classification reflects not merely geometrical changes in the leading ODW front, but also distinct changes in the underlying reacting flow structure.

Furthermore, the persistence of the complete five-zone hierarchy upon removing the meridional symmetry boundaries demonstrates that the successive pseudo-cellular, irregular cellular, and regular cellular regimes are not artifacts of the quarter-cone symmetry confinement. Rather, the symmetry planes primarily influence the local morphology and development of these structures, without determining their existence or their overall streamwise ordering. The full-cone configuration additionally reveals that the nominal streamwise boundaries between the successive cellular regimes need not correspond to perfectly axisymmetric transition lines, owing to the circumferentially non-uniform development of the transverse wave structures.

While the large irregular cells in Zone~D are well resolved on the $9.76\ \mu\mathrm{m}$ full-cone mesh, the finer cellular structures in Zone~E are represented with fewer grid points across their characteristic length scales compared to the $7.32\ \mu\mathrm{m}$ large quarter-cone simulation. Although the characteristic cell spacing and overall regular cellular morphology remain discernible in both the external and clipped surface views, as well as in the temperature projection, the detailed internal corrugations and smaller-scale transverse wave interactions may be more sensitive to spatial resolution.

Based on our GPU memory scaling (Table~\ref{tab:ch7_gpu_scaling}), retaining $7.32\ \mu\mathrm{m}$ resolution across the entire full-cone domain at $15\text{--}20\%$ Level-3 AMR coverage ($5.1\text{--}6.8 \times 10^9$ cells) would require $\sim 430\text{--}573$ NVIDIA H100 GPUs at $12 \times 10^6$ cells/GPU (or approximately $1/1.75$ of this GPU count on higher-memory-capacity H200 GPUs).

Nevertheless, taken together, the small quarter-cone, large quarter-cone, and full-cone simulations establish both the $1.5\ \mathrm{cm}$ axial domain-length requirement for capturing the complete downstream cellular development under the present operating conditions and the intrinsic five-zone spatial structure of the 3D conical ODW. The full-cone simulation, in particular, establishes the robustness of this spatial hierarchy in the absence of artificial meridional symmetry confinement, while additionally revealing the circumferential non-uniformity, internal three-dimensional transverse wave morphology, and associated thermal disturbances accompanying the successive stages of cellular development.
\subsection{Wedge-Induced ODW: Five-Zone Structure and Domain-Length Requirements}
\label{sec:ch7_wedge}

We next analyze the 3D extruded wedge simulated on the $0.5 \times 0.375 \times 0.5\ \mathrm{cm}^3$ domain ($\Delta x_{\mathrm{finest}} = 2.44\ \mu\mathrm{m}$, $12.8\ \mathrm{pts}/\Delta_{\mathrm{ind}}$) at $t_{\mathrm{end}} = 3.5\ \mu\mathrm{s}$, alongside the matched 2D wedge baseline ($0.5 \times 0.375\ \mathrm{cm}^2$, $\Delta x_{\mathrm{finest}} = 2.44\ \mu\mathrm{m}$). 
\begin{figure*}[tp]
    \centering
    \includegraphics[width=0.98\textwidth,height=0.78\textheight,keepaspectratio]{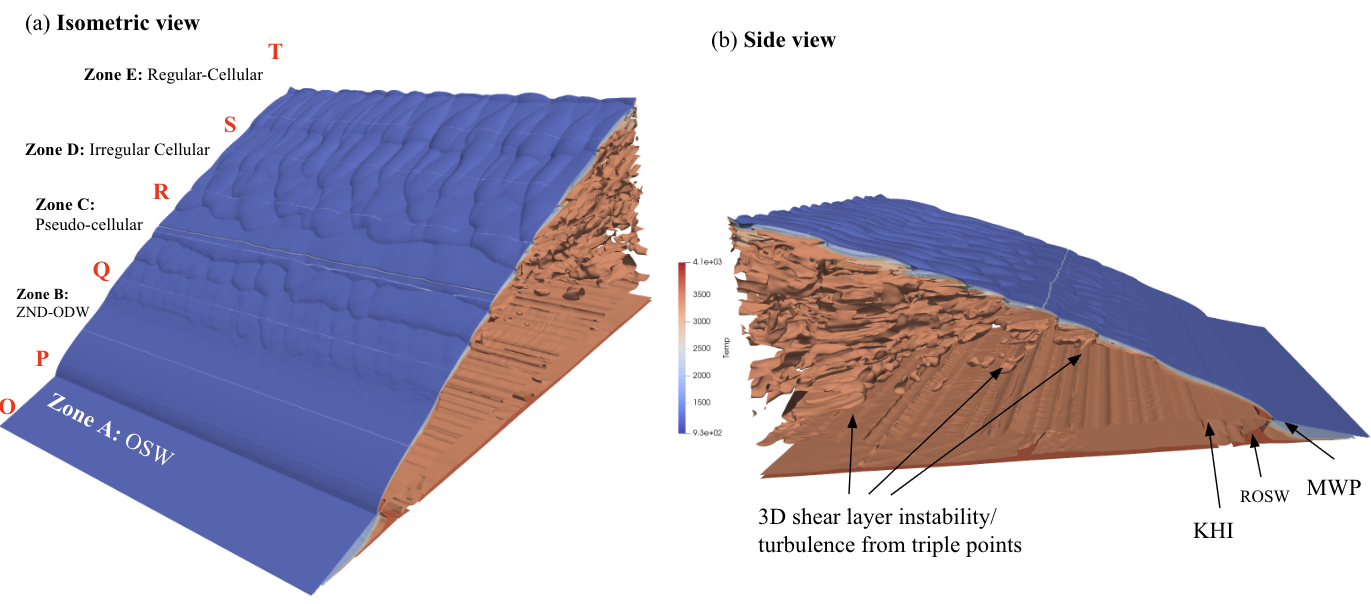}
    \caption{Three-dimensional temperature-colored iso-surface visualization of the 3D extruded wedge-induced ODW ($0.5 \times 0.375 \times 0.5\ \mathrm{cm}^3$, $\Delta x_{\mathrm{finest}} = 2.44\ \mu\mathrm{m}$) at $t = 3.5\ \mu\mathrm{s}$ with periodic spanwise boundary conditions:
    (a)~isometric view illustrating the five-zone spatial hierarchy (Zones~A--E, demarcated sequentially by points O--P--Q--R--S--T), from the smooth planar OSW to the downstream cellular ODW front; and
    (b)~side view exposing the internal shock--induction--reaction structure, highlighting the abrupt MWP transition, reflected oblique shock wave (ROSW), Kelvin--Helmholtz instability (KHI), and the progressive development of three-dimensional shear-layer instabilities originating from the cellular triple-point structures.}
    \label{fig:ch7_wedge_zones}
\end{figure*}

Because the post-detonation ZND pressure ($P_d$) substantially exceeds the post-OSW pressure ($P_s$) ($P_d/P_s \ge 1.3$~\cite{Miao2018}), the 3D wedge retains the abrupt OSW-to-ODW transition type, characterized by a sharp MWP deflection, a Reflected Oblique Shock Wave (ROSW) interacting with the wedge boundary layer, and a trailing KHI shear layer. These features are clearly identifiable in the side view of Fig.~\ref{fig:ch7_wedge_zones}(b), which exposes the internal structure of the reacting flow from the initial OSW-to-ODW transition through the downstream cellular regimes.

The isometric view in Fig.~\ref{fig:ch7_wedge_zones}(a) reveals a progressive departure from the initially smooth, spanwise-uniform wave front toward an increasingly corrugated three-dimensional detonation surface. The upstream OSW remains essentially planar, with a pronounced change in the inclination of the leading wave front at point~P marking the abrupt transition to the ZND-like ODW. Immediately downstream of this transition, the detonation surface remains comparatively smooth, before developing weak spanwise undulations and elongated pseudo-cellular structures beyond point~Q. Farther downstream, the leading wave front exhibits pronounced cellular indentations with intersecting transverse wave traces, eventually relaxing toward a more organized cellular array near the outflow boundary.

The side view additionally reveals that the downstream development of cellularity is not restricted to the leading ODW surface, but is accompanied by a substantial transformation of the underlying three-dimensional reacting flow. Immediately downstream of the MWP, the internal high-temperature iso-surfaces remain relatively smooth and organized, apart from the localized disturbances associated with the ROSW and the trailing KHI shear layer. With the onset of cellularity, these comparatively smooth structures give way to increasingly distorted shear layers and irregular, folded iso-surfaces extending from the leading detonation front into the post-detonation region. The progressive increase in the complexity of these internal structures is consistent with the development and interaction of shear layers originating from the cellular triple points, as highlighted by the arrows in Fig.~\ref{fig:ch7_wedge_zones}(b).

\begin{figure*}[tp]
    \centering
    \includegraphics[width=0.98\textwidth,height=0.78\textheight,keepaspectratio]{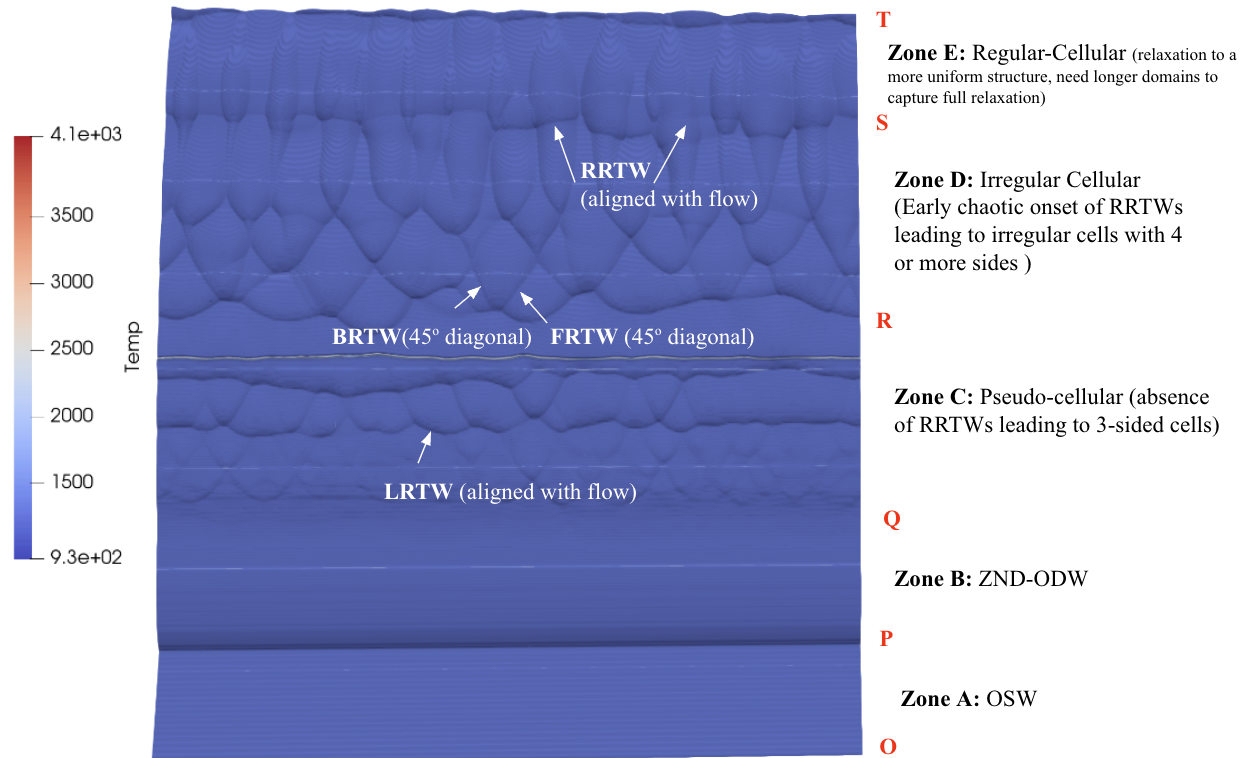}
    \caption{Top view of the three-dimensional temperature-colored iso-surface of the wedge-induced ODW ($0.5 \times 0.375 \times 0.5\ \mathrm{cm}^3$, $\Delta x_{\mathrm{finest}} = 2.44\ \mu\mathrm{m}$) at $t = 3.5\ \mu\mathrm{s}$, illustrating the transverse wave topology underlying the five-zone spatial hierarchy (Zones~A--E). The pseudo-cellular structures in Zone~C are characterized by the absence of RRTWs, resulting in predominantly three-sided cells. The subsequent emergence of flow-aligned RRTWs and their interaction with the diagonally oriented BRTWs and FRTWs produces irregular cells with four or more sides in Zone~D. Farther downstream, Zone~E exhibits the initial relaxation of these irregular cellular structures toward a more spatially uniform cellular array.}
    \label{fig:ch7_wedge_zones_top}
\end{figure*}

The top-view visualization in Fig.~\ref{fig:ch7_wedge_zones_top} provides a more direct representation of the transverse wave topology underlying the successive morphological regimes. In particular, the absence of conical curvature in the extruded wedge configuration allows the orientation of the transverse wave structures relative to the mean flow direction, as well as the geometry of the resulting cellular patterns, to be distinguished more clearly. The transverse wave traces associated with the BRTWs and FRTWs are oriented along opposing diagonals at approximately $45^\circ$ to the flow direction, whereas the LRTWs and RRTWs exhibit predominantly flow-aligned orientations.

The distinction between the pseudo-cellular and fully cellular regimes is particularly evident in this visualization. Within Zone~C, the absence of RRTWs results in predominantly three-sided pseudo-cellular~\cite{Ramachandran2024} structures. The subsequent emergence of RRTWs beyond point~R introduces an additional family of transverse wave traces, modifying the connectivity of the cellular structures and producing irregular cells with four or more sides. During the initial development of these RRTWs, the cellular structures exhibit appreciable variations in their size, aspect ratio, orientation, and streamwise extent. Farther downstream, the spacing and orientation of the transverse wave traces become more uniform, resulting in the initial establishment of the regular cellular morphology characteristic of Zone~E.

Consistent with the five-zone hierarchy identified in the 3D conical ODW, the combined isometric, side, and top views in Figs.~\ref{fig:ch7_wedge_zones} and~\ref{fig:ch7_wedge_zones_top} establish \textbf{five distinct morphological zones (Zones~A--E)} along the 3D wedge-induced ODW front, demarcated sequentially by points O--P--Q--R--S--T:

\begin{itemize}

    \item \textbf{Zone~A (O--P, OSW, $L_{\mathrm{OSW}} \approx 0.08\ \mathrm{cm}$):}
    A planar attached OSW stabilized at an angle of $14.8^\circ$ relative to the wedge wall, enclosing a spanwise-uniform induction layer. As evident from both the isometric and top views, the OSW exhibits a smooth, nearly featureless planar morphology, without appreciable spanwise corrugations or transverse wave structures. The downstream end of this region at point~P is characterized by a pronounced change in the inclination of the leading wave front, corresponding to the abrupt OSW-to-ODW transition. The absence of appreciable spanwise disturbances in this region is consistent with the predominantly two-dimensional nature of the upstream inert shock structure.

    \item \textbf{Zone~B (P--Q, Smooth ZND-ODW, $\approx0.107\ \mathrm{cm}$):}
    Immediately downstream of the MWP, a smooth ZND-like ODW front inclined at $25.12^\circ$ relative to the wedge wall is established. Despite the abrupt increase in wave angle and the establishment of the detonation structure, the leading ODW surface remains comparatively smooth and spanwise-uniform over this region. The side view in Fig.~\ref{fig:ch7_wedge_zones}(b) additionally reveals the ROSW and the KHI shear-layer structure associated with the MWP transition, while the leading detonation front itself remains largely devoid of cellular corrugations.

    Unlike the sharp Zone~B-to-C transition observed in 2D, mild spanwise undulations emerge gradually across the downstream end of Zone~B in 3D. These initial disturbances are distinguishable in the top view of Fig.~\ref{fig:ch7_wedge_zones_top} as weak surface variations preceding the establishment of the more pronounced pseudo-cellular structures beyond point~Q.

    \item \textbf{Zone~C (Q--R, Pseudo-cellular, $\approx 0.06\ \mathrm{cm}$):}
    A narrow pseudo-cellular regime characterized by a pseudo-cell spacing of $0.03 \pm 0.01\ \mathrm{cm}$. The onset of pseudo-cellularity is manifested through the appearance of elongated, weakly organized cellular indentations along the leading ODW surface, as seen in both the isometric and top views. The top-view visualization in Fig.~\ref{fig:ch7_wedge_zones_top} further reveals the presence of predominantly flow-aligned LRTWs within this region.

    Importantly, the absence of RRTWs distinguishes the transverse wave topology of Zone~C from that of the subsequent fully cellular regimes. Consequently, the pseudo-cellular structures exhibit predominantly three-sided geometries, rather than the four- or multi-sided cellular patterns observed farther downstream. The classification of this region as pseudo-cellular is therefore based not merely on the relatively weak amplitude of the wave-front corrugations, but also on the incomplete transverse wave topology underlying the observed cellular structures.

    Compared to the 2D wedge baseline at the same $t = 3.5\ \mu\mathrm{s}$ instant---where Zone~C spans $0.316\ \mathrm{cm}$ and dominates the entire downstream front---three-dimensionality substantially compresses Zone~C and promotes the earlier spatial onset of fully cellular structures. This reduction in the streamwise extent of the pseudo-cellular region is consistent with the availability of additional spanwise modes of transverse wave interaction in the 3D configuration.

    \item \textbf{Zone~D (R--S, Irregular Cellular, $\approx 0.221\ \mathrm{cm}$):}
    Beyond point~R, the emergence of RRTWs leads to a pronounced transformation of the cellular topology along the ODW front. As illustrated in Fig.~\ref{fig:ch7_wedge_zones_top}, the diagonally oriented BRTWs and FRTWs intersect with the predominantly flow-aligned transverse wave structures, resulting in irregular cellular patterns with four or more sides. Unlike the predominantly three-sided pseudo-cells observed in Zone~C, the cellular structures within Zone~D exhibit appreciable variations in their size, shape, aspect ratio, and orientation, reflecting the initially irregular development and interaction of the transverse wave families.

    The isometric view in Fig.~\ref{fig:ch7_wedge_zones}(a) reveals the corresponding increase in the amplitude of the three-dimensional surface corrugations, with pronounced cellular indentations extending across the spanwise direction. The side view further demonstrates that the establishment of this irregular cellular regime is accompanied by substantial deformation of the underlying reacting layers, manifested through folded and fragmented high-temperature iso-surfaces extending into the post-detonation flow. These structures are consistent with the development of three-dimensional shear-layer instabilities associated with the cellular triple points.

    The onset of RRTWs and the resulting increase in the number of sides of the cellular structures provide a topological criterion for distinguishing the fully cellular Zone~D from the preceding pseudo-cellular Zone~C, independent of the characteristic cell dimensions alone.

    \item \textbf{Zone~E (S--T, Regular Cellular, $\approx 0.08\ \mathrm{cm}$):}
    Farther downstream, beyond point~S, the irregular cellular structures begin to relax toward a more uniformly distributed cellular array. In contrast to the appreciable variations in cellular geometry observed within Zone~D, the transverse wave structures within Zone~E exhibit comparatively uniform spanwise spacing, more consistent streamwise orientations, and a more repetitive cellular morphology. This increased spatial organization is particularly evident in the downstream portion of the top view in Fig.~\ref{fig:ch7_wedge_zones_top}, where the initially irregular cellular pockets give way to a more ordered array of elongated cellular structures.

    The corresponding isometric view in Fig.~\ref{fig:ch7_wedge_zones}(a) reveals a relatively repetitive sequence of cellular corrugations extending across the spanwise direction near the downstream boundary. Although these structures remain appreciably three-dimensional, their increased spatial regularity distinguishes them from the initial irregular cellular regime immediately following the onset of RRTWs.

    However, unlike the larger full-cone configuration, the compact $0.5\ \mathrm{cm}$ axial wedge domain captures primarily the initial relaxation toward regular cellularity, rather than a fully developed, asymptotically regular cellular regime. Residual variations in cellular dimensions and morphology remain evident near the downstream boundary, suggesting that additional downstream development is required before a statistically stationary regular cellular structure can be established.

\end{itemize}

Across the combined cellular region (Zones~D--E), the characteristic cell width is approximately $0.045 \pm 0.01\ \mathrm{cm}$. This value characterizes the cellular structures resolved within the present compact wedge domain and should not be interpreted as the asymptotic regular cell width of a fully developed Zone~E. The spatial organization of the cells, rather than a demonstrated convergence toward a particular cell width, provides the primary morphological distinction between Zones~D and~E in the present configuration.

\begin{figure*}[tp]
    \centering
    \includegraphics[width=0.98\textwidth,height=0.78\textheight,keepaspectratio]{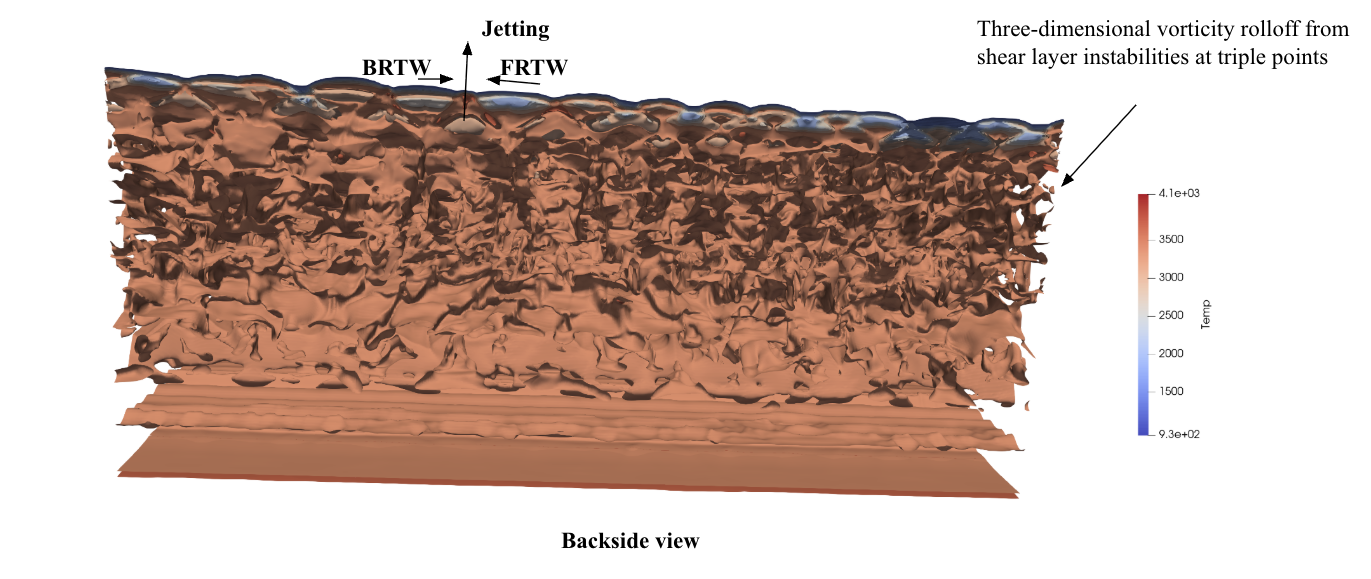}
    \caption{Backside view of the three-dimensional temperature-colored iso-surface of the wedge-induced ODW ($0.5 \times 0.375 \times 0.5\ \mathrm{cm}^3$, $\Delta x_{\mathrm{finest}} = 2.44\ \mu\mathrm{m}$) at $t = 3.5\ \mu\mathrm{s}$, exposing the internal structure of the cellular post-detonation flow. The interaction of the BRTW and FRTW is associated with localized jetting near the leading ODW front, as indicated by the arrows. The highly distorted internal iso-surfaces illustrate the three-dimensional shear-layer roll-up associated with the cellular triple points and the resulting complex vortical morphology within the post-detonation region.}
    \label{fig:ch7_wedge_back}
\end{figure*}

\subsubsection{Internal Three-Dimensional Cellular Structure and Jetting}

While the top-view visualization primarily reveals the topology of the transverse wave structures along the leading ODW surface, the backside view in Fig.~\ref{fig:ch7_wedge_back} provides complementary insight into the internal three-dimensional structure of the cellular detonation. In particular, the backside perspective exposes the high-temperature reacting region beneath the corrugated leading ODW front, allowing the localized jetting structures and the development of the underlying shear-layer instabilities to be distinguished more clearly.

The leading ODW surface exhibits a sequence of spanwise cellular corrugations, beneath which a highly distorted network of folded, fragmented, and interconnected high-temperature iso-surfaces is observed. The marked contrast between the relatively organized leading wave-front corrugations and the complex internal iso-surface morphology illustrates the substantial three-dimensionality of the post-detonation flow, even in regions where the external cellular structure begins to exhibit increased spatial regularity.

A particularly notable feature of the backside visualization is the localized jetting structure associated with the interaction of the BRTW and FRTW, as highlighted in Fig.~\ref{fig:ch7_wedge_back}. The convergence of the oppositely directed transverse wave structures is accompanied by a localized protrusion near the leading detonation front, consistent with the formation of a jetting structure within the cellular detonation. The presence of such localized structures in the wedge-induced ODW illustrates that jetting is not restricted to geometrically confined or conically curved detonation configurations, but can also arise through transverse wave interactions along an otherwise planar ODW front.

In addition to the localized jetting structures, the backside view reveals an extensive network of highly distorted internal iso-surfaces beneath the leading cellular front. The folded and rolled-up morphology of these surfaces is consistent with the development of three-dimensional shear-layer instabilities originating from the cellular triple points. These structures extend over a substantial portion of the exposed post-detonation region and exhibit appreciable variations in their orientation, spatial extent, and degree of deformation. In contrast, the lower portion of the exposed reacting region retains comparatively smooth, elongated, and approximately parallel iso-surface structures.

The side and backside views in Figs.~\ref{fig:ch7_wedge_zones}(b) and~\ref{fig:ch7_wedge_back}, respectively, thus provide complementary representations of the development of the internal shear-layer structures. The side view captures their progressive streamwise development following the onset of cellularity, whereas the backside view exposes their complex three-dimensional morphology across the spanwise direction. Together, these visualizations illustrate that the establishment of cellularity along the leading ODW front is accompanied by a substantial increase in the structural complexity of the underlying reacting flow.

Importantly, the initial relaxation of the leading detonation front toward a more regular cellular morphology does not necessarily imply a corresponding reduction in the complexity of the internal post-detonation flow. As evident from the combined external and internal visualizations, relatively organized cellular corrugations along the leading wave front can coexist with highly distorted internal reacting layers. Consequently, the regularity of the leading cellular structure and the complexity of the underlying three-dimensional shear-layer dynamics represent complementary, rather than interchangeable, characteristics of the wedge-induced ODW.

\subsubsection{Domain-Length Requirements and Comparison with the 2D Wedge and 3D Cone}

The combined isometric, side, top, and backside visualizations establish that the 3D wedge-induced ODW follows the same qualitative \textbf{five-zone spatial hierarchy (Zones~A--E)} identified in the 3D conical ODW. In particular, the persistence of this hierarchy in the absence of axisymmetric conical curvature demonstrates that the successive pseudo-cellular, irregular cellular, and regular cellular regimes are not exclusive to the conical configuration. Rather, they are associated with the progressive development, interaction, and spatial organization of the three-dimensional transverse wave structures along the ODW front.

Nevertheless, an important distinction remains between the degree of downstream cellular development captured in the present wedge and cone configurations. While all five morphological zones are identifiable within the compact $0.5\ \mathrm{cm}$ axial wedge domain, the regular cellular region (Zone~E) remains comparatively underdeveloped. Preliminary inspection of the downstream axial slices suggests a subdivision of the approximately $0.30\ \mathrm{cm}$ combined cellular region into an initially irregular cellular region followed by a more organized downstream cellular region. The top-view visualization in Fig.~\ref{fig:ch7_wedge_zones_top} provides additional evidence for this subdivision through the initially irregular onset of RRTWs, followed by their relaxation toward a more uniformly distributed transverse wave structure.

However, the limited downstream fetch prevents a definitive assessment of the asymptotic cell spacing, spatial uniformity, and statistical stationarity of Zone~E. On a longer wedge domain, further relaxation toward finer or more uniformly distributed cellular arrays may occur. Consequently, \textbf{a longer axial domain is required for the 3D wedge to capture the complete relaxation toward a fully developed regular cellular regime}, rather than simply to identify the existence of all five morphological zones. This distinction is important when comparing the characteristic cellular dimensions of the compact wedge configuration against those of the more extensively developed cellular region in the larger conical domains.

Comparing the 3D wedge against the 2D wedge baseline (not shown) at $t = 3.5\ \mu\mathrm{s}$ also isolates the role of planar three-dimensionality. Both configurations exhibit an identical OSW length ($0.08\ \mathrm{cm}$) and comparable wave angles ($14.8^\circ$ OSW and $25.12^\circ$ ODW in 3D vs.\ $14.1^\circ$ and $24.2^\circ$ in 2D). Thus, adding a periodic spanwise dimension does not substantially alter the bulk wave deflection angles of the planar wedge. The considerably larger differences in wave angles and zone lengths between the wedge and cone configurations are instead primarily associated with the axisymmetric conical geometry and the corresponding differences in the post-shock and post-detonation flow structures.

The principal manifestation of three-dimensionality in the planar wedge is therefore not a substantial modification of the bulk OSW-to-ODW transition geometry, but rather a pronounced modification of the downstream cellular development. In particular, the availability of spanwise transverse wave interactions substantially reduces the streamwise extent of the pseudo-cellular regime, promotes the establishment of irregular and subsequently more organized cellular structures, and introduces localized jetting and complex three-dimensional shear-layer structures within the post-detonation flow. These features cannot be fully represented within the matched 2D wedge configuration.

On both the 3D wedge and 3D cone at $t = 3.5\ \mu\mathrm{s}$, the local ODW angle decreases slightly with downstream distance from the MWP, reflecting an intermediate transient curvature consistent with the gradual wave-front straightening observed in the corresponding 2D simulations, where the steady-state structure is approached near $t \approx 12.5\ \mu\mathrm{s}$~\cite{Ramachandran2024}.

Taken together, the 3D wedge and conical simulations establish the robustness of the five-zone spatial hierarchy across both planar and axisymmetric ODW configurations under the present operating conditions. While the upstream shock-to-detonation transition and the quantitative dimensions of the successive zones remain sensitive to the configuration geometry, the qualitative sequence of transverse wave development---from the smooth ZND-like ODW, through the three-sided pseudo-cellular structures and irregular multi-sided cells, to the increasingly regular cellular array---is preserved. The present results therefore highlight the importance of both three-dimensionality and sufficient downstream domain length in capturing the complete spatial development of cellular oblique detonation structures.

\subsection{Quantitative Comparison: Stronger Wedge ODW vs.\ Cone ODW}
\label{sec:ch7_comp_wedge_cone}

Having established the five-zone spatial hierarchy for both the 3D wedge and conical ODW configurations, we next quantify the influence of compression geometry on the detonation strength and the characteristic spatial scales of the resulting wave structures. Tables~\ref{tab:ch7_angles_cells} and~\ref{tab:ch7_zone_lengths} compile the quantitative geometric parameters---pseudo-cell spacing, cellular width, OSW length, OSW angle, ODW stabilization angle, and front-wise zone lengths (Zones~A--E)---across all five configurations simulated in PeleC.

\begin{table*}[tp]
\centering
\caption{Quantitative comparison of pseudo-cell size, cellular width, OSW length, OSW angle, and ODW stabilization angle (measured relative to the solid wall) across the 2D wedge, 3D wedge, 3D quarter-cones, and 3D full cone simulated in PeleC.}
\label{tab:ch7_angles_cells}
\footnotesize
\resizebox{\textwidth}{!}{%
\begin{tabular}{@{}lccccc@{}}
\toprule
\textbf{Simulation} & \textbf{Pseudo-cell} & \textbf{Cell size} & \textbf{OSW length} & \textbf{OSW angle} & \textbf{ODW angle} \\
 & \textbf{size (cm)} & \textbf{(cm)} & \textbf{(cm)} & \textbf{(deg)} & \textbf{(deg)} \\
\midrule
2D Wedge ($0.5\ \mathrm{cm}$, $t = 3.5\ \mu\mathrm{s}$) 
& $0.03 \pm 0.01$ 
& N/A\textsuperscript{a} 
& $0.08$ 
& $14.1^\circ$ 
& $24.2^\circ$ \\

3D Wedge ($0.5\ \mathrm{cm}$, $t = 3.5\ \mu\mathrm{s}$) 
& $0.03 \pm 0.01$ 
& $0.045 \pm 0.01$ 
& $0.08$ 
& $14.8^\circ$ 
& $25.12^\circ$ \\

3D Quarter-Cone (Small, $0.5\ \mathrm{cm}$) 
& N/A\textsuperscript{b} 
& N/A\textsuperscript{b} 
& $0.36$ ($4.5\times$) 
& $7.2^\circ$ 
& $14.3^\circ$ \\

3D Quarter-Cone (Large, $1.5\ \mathrm{cm}$) 
& $0.033$ 
& $0.033$ (az.) / $0.023$ (ax.)\textsuperscript{c} 
& $0.35$ ($4.4\times$) 
& $7.2^\circ$ 
& $14.3^\circ$ \\

3D Full Cone ($1.5\ \mathrm{cm}$, $t = 3.5\ \mu\mathrm{s}$) 
& $0.03 \pm 0.01$ 
& $0.02 \pm 0.01$ 
& $0.32$ ($4.0\times$) 
& $9.4^\circ$ 
& $10.0^\circ$\textsuperscript{d} \\

\bottomrule
\end{tabular}%
}

\vspace{0.15cm}
\begin{minipage}{\textwidth}
\scriptsize
\textsuperscript{a}At $t = 3.5\ \mu\mathrm{s}$, the 2D wedge front is predominantly occupied by Zone~C pseudo-cells.

\textsuperscript{b}The small $0.5\ \mathrm{cm}$ quarter-cone domain terminates before the full pseudo-cellular or cellular zones develop.

\textsuperscript{c}Bulk centerline statistics in Zone~E (azimuthal/axial); near-symmetry-wall cells span $0.021\text{--}0.040\ \mathrm{cm}$ (az.) and $0.021\text{--}0.024\ \mathrm{cm}$ (ax.).

\textsuperscript{d}Measured at $t = 3.5\ \mu\mathrm{s}$ during early-to-intermediate stabilization; the ODW angle evolves further toward steady state.

The OSW length ratios in parentheses are normalized by the corresponding 3D wedge value.
\end{minipage}
\end{table*}

\begin{table*}[tp]
\centering
\caption{Comparison of front-wise zone lengths (in $\mathrm{cm}$) across Zones~A--E for the 2D wedge, 3D wedge, 3D quarter-cones, and 3D full cone simulated in PeleC.}
\label{tab:ch7_zone_lengths}
\footnotesize
\resizebox{\textwidth}{!}{%
\begin{tabular}{@{}lccccc@{}}
\toprule
\textbf{Simulation} 
& \textbf{Zone~A} 
& \textbf{Zone~B} 
& \textbf{Zone~C} 
& \textbf{Zone~D} 
& \textbf{Zone~E} \\

& \textbf{(OSW)} 
& \textbf{(ZND-ODW)} 
& \textbf{(Pseudo-cellular)} 
& \textbf{(Irregular cellular)} 
& \textbf{(Regular cellular)} \\

\midrule
2D Wedge ($0.5\ \mathrm{cm}$, $t = 3.5\ \mu\mathrm{s}$) 
& $0.08$ 
& $0.147$ 
& $0.316$\textsuperscript{a} 
& N/A 
& N/A \\

3D Wedge ($0.5\ \mathrm{cm}$, $t = 3.5\ \mu\mathrm{s}$) 
& $0.08$ 
& $0.107$ 
& $0.06$\textsuperscript{b} 
& $0.221$\textsuperscript{b} 
& $0.08$\textsuperscript{b} \\

3D Quarter-Cone (Small, $0.5\ \mathrm{cm}$) 
& $0.36$ 
& $0.27$ 
& N/A\textsuperscript{c} 
& N/A\textsuperscript{c} 
& N/A\textsuperscript{c} \\

3D Quarter-Cone (Large, $1.5\ \mathrm{cm}$) 
& $0.36$ 
& $0.23$ 
& $0.30$ 
& $0.43$ 
& $0.46$ \\

3D Full Cone ($1.5\ \mathrm{cm}$, $t = 3.5\ \mu\mathrm{s}$) 
& $0.33$ 
& $0.26$ 
& $0.14$ 
& $0.54$ 
& $0.58$ \\

\bottomrule
\end{tabular}%
}

\vspace{0.15cm}
\begin{minipage}{\textwidth}
\scriptsize
\textsuperscript{a}The 2D wedge predominantly displays pseudo-cellular structures at $t = 3.5\ \mu\mathrm{s}$, with Zone~C extending to the downstream boundary.

\textsuperscript{b}Zone boundaries are identified based on the transverse wave topology and cellular morphology. Zone~E represents the initial relaxation toward regular cellularity; a longer axial domain is required to capture its complete downstream development.

\textsuperscript{c}The small quarter-cone domain terminates before the establishment of the downstream cellular regimes, motivating the extension to a $1.5\ \mathrm{cm}$ axial domain.
\end{minipage}
\end{table*}

\subsubsection{Comparison of Wave Geometry and Characteristic Spatial Scales}

The geometric statistics in Tables~\ref{tab:ch7_angles_cells} and~\ref{tab:ch7_zone_lengths} provide quantitative evidence of substantially stronger compression on the 3D wedge than on the 3D cone at identical inflow conditions and compression half-angle ($\theta = 24^\circ$). At the matched $t = 3.5\ \mu\mathrm{s}$ evaluation time, the 3D wedge exhibits an OSW length of $0.08\ \mathrm{cm}$, corresponding to one-quarter of that observed on the 3D full cone ($0.32\ \mathrm{cm}$) and approximately one-quarter to one-fifth of those observed on the quarter-cone configurations ($0.35\text{--}0.36\ \mathrm{cm}$). The substantially shorter spatial distance required for detonation initiation on the wedge is consistent with stronger leading-shock compression and a correspondingly shorter post-OSW induction process.

The stronger compression is also reflected in the considerably steeper wave angles observed on the wedge. The OSW angle relative to the solid wall is $14.8^\circ$ for the 3D wedge, approximately $1.6\times$ that of the 3D full cone ($9.4^\circ$). The difference is even more pronounced following the OSW-to-ODW transition, with the 3D wedge exhibiting an ODW angle of $25.12^\circ$, approximately $2.5\times$ that of the developing 3D full-cone ODW ($10.0^\circ$). Even relative to the quasi-steady quarter-cone ODW angle ($14.3^\circ$), the corresponding wedge angle remains approximately $1.76\times$ larger.

A systematic elongation of the characteristic spatial development scales is observed on the conical configuration. Relative to the 3D wedge, the full-cone Zones~A, B, and C are approximately $4.1\times$, $2.4\times$, and $2.3\times$ longer, respectively. The irregular cellular Zone~D similarly extends over $0.54\ \mathrm{cm}$ on the full cone, compared to $0.221\ \mathrm{cm}$ on the wedge. The largest relative difference is observed for Zone~E ($0.58\ \mathrm{cm}$ on the full cone vs.\ $0.08\ \mathrm{cm}$ on the wedge), although this comparison is additionally influenced by the substantially shorter computational domain and the incomplete downstream cellular relaxation of the wedge configuration.

Interestingly, despite the considerable differences in the wave angles and spatial extents of the successive morphological zones, the characteristic pseudo-cell spacing remains approximately $0.03 \pm 0.01\ \mathrm{cm}$ across the 2D wedge, 3D wedge, and 3D full-cone configurations. The characteristic pseudo-cell spacing therefore appears considerably less sensitive to the compression geometry than the streamwise distance over which pseudo-cellularity develops.

In contrast, the characteristic width of the developed cellular structures differs appreciably between the two geometries. The 3D wedge exhibits a characteristic cell width of $0.045 \pm 0.01\ \mathrm{cm}$, approximately $2.25\times$ the $0.02 \pm 0.01\ \mathrm{cm}$ characteristic width observed within the regular cellular region of the full cone. However, the incomplete cellular relaxation within the compact wedge domain precludes interpreting this difference exclusively as an intrinsic dependence of the asymptotic cellular dimensions on compression geometry.

\subsubsection{Gas-Dynamic and Thermochemical Profiles Across the ODW Front}

\begin{figure*}[tp]
    \centering
    \includegraphics[width=0.98\textwidth,height=0.78\textheight,keepaspectratio]{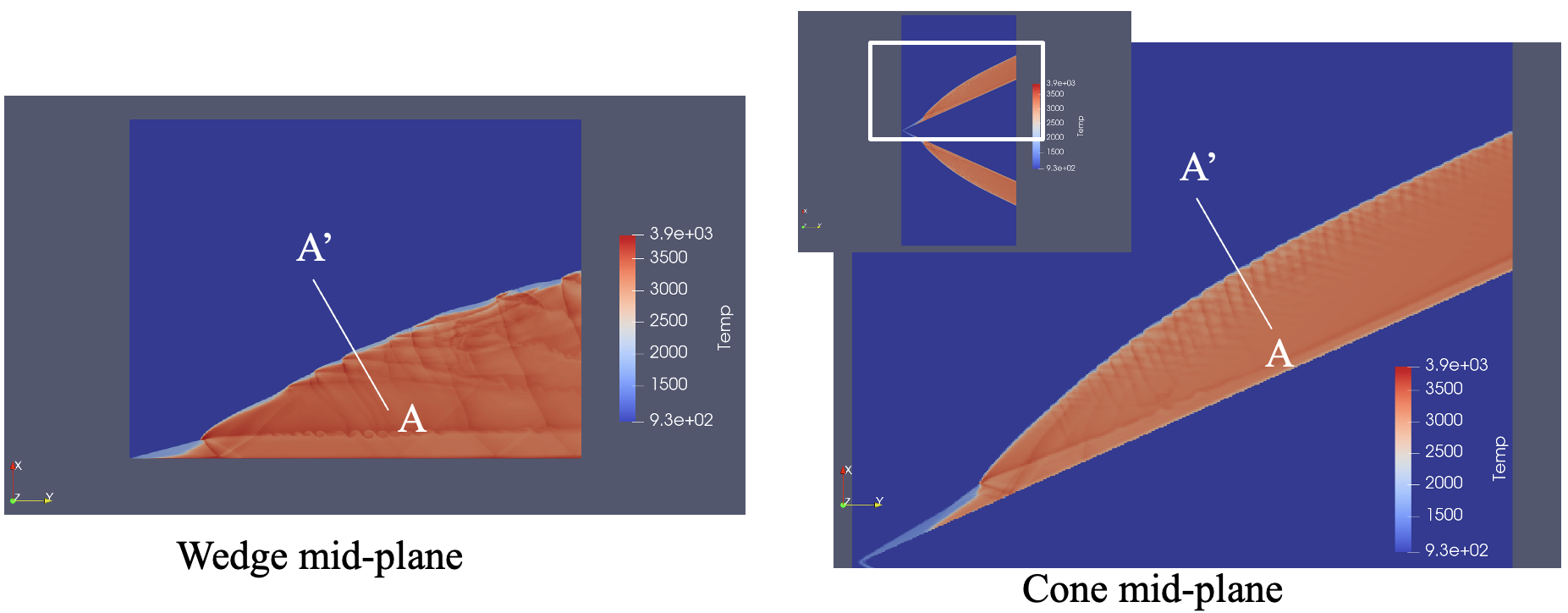}
    \caption{Mid-plane temperature contours of the 3D wedge-induced ODW (left) and 3D full-cone ODW (right) at $t = 3.5\ \mu\mathrm{s}$, illustrating the ODW-normal sampling line $\mathrm{AA'}$ used to extract the gas-dynamic and thermochemical profiles. The inset in the conical configuration illustrates the location of the enlarged mid-plane region. Both contours utilize the same temperature range to facilitate a direct comparison of the reacting flow structure.}
    \label{fig:ch7_aa_refline}
\end{figure*}

To directly quantify the differences in the detonation strength between the planar and axisymmetric configurations, gas-dynamic and thermochemical profiles are extracted along the ODW-normal sampling line $\mathrm{AA'}$ on the mid-plane of both the 3D wedge and 3D full cone at $t = 3.5\ \mu\mathrm{s}$, as illustrated in Fig.~\ref{fig:ch7_aa_refline}.

\begin{figure*}[tp]
    \centering
    \includegraphics[width=0.98\textwidth,height=0.78\textheight,keepaspectratio]{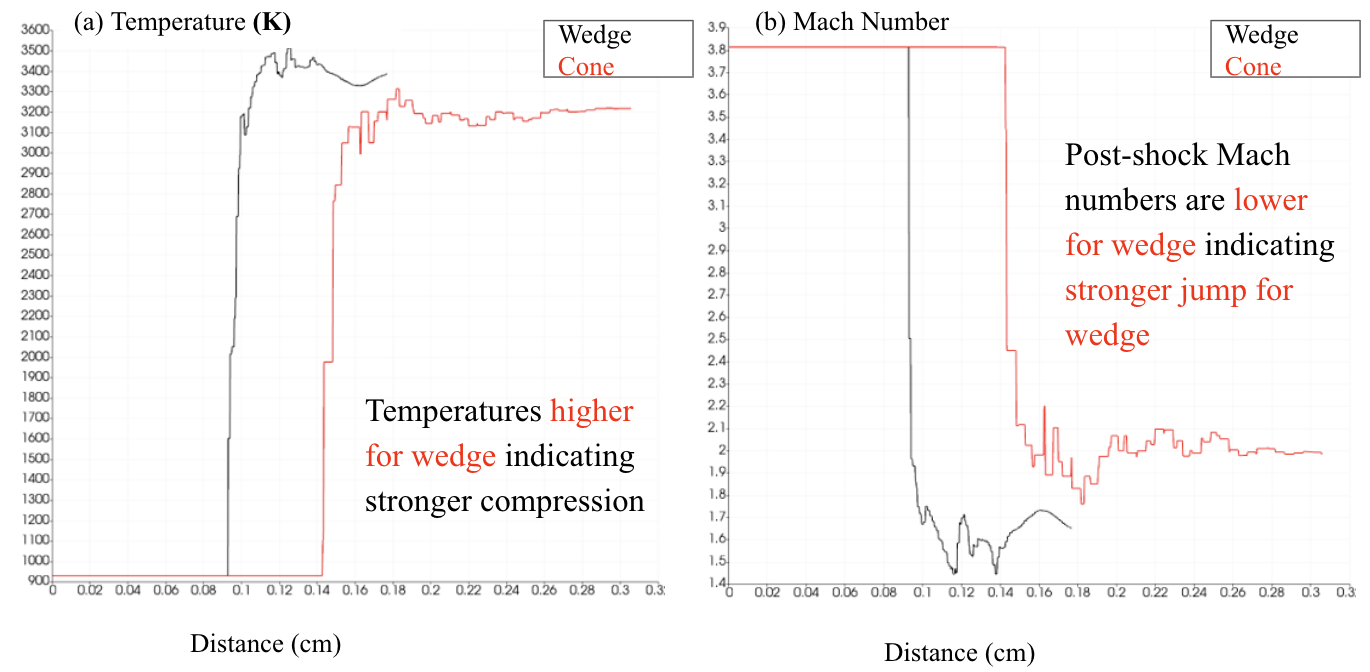}
    \caption{Comparison of gas-dynamic profiles extracted along the ODW-normal mid-plane sampling lines $\mathrm{AA'}$ shown in Fig.~\ref{fig:ch7_aa_refline} for the 3D wedge (black) and 3D full cone (red) at $t = 3.5\ \mu\mathrm{s}$:
    (a)~static temperature and
    (b)~local Mach number.
    The higher post-detonation temperatures and lower post-detonation Mach numbers observed on the wedge are consistent with stronger compression and more pronounced gas-dynamic modification across the ODW front.}
    \label{fig:ch7_temp_mach_comp}
\end{figure*}

\begin{figure*}[tp]
    \centering
    \includegraphics[width=0.98\textwidth,height=0.78\textheight,keepaspectratio]{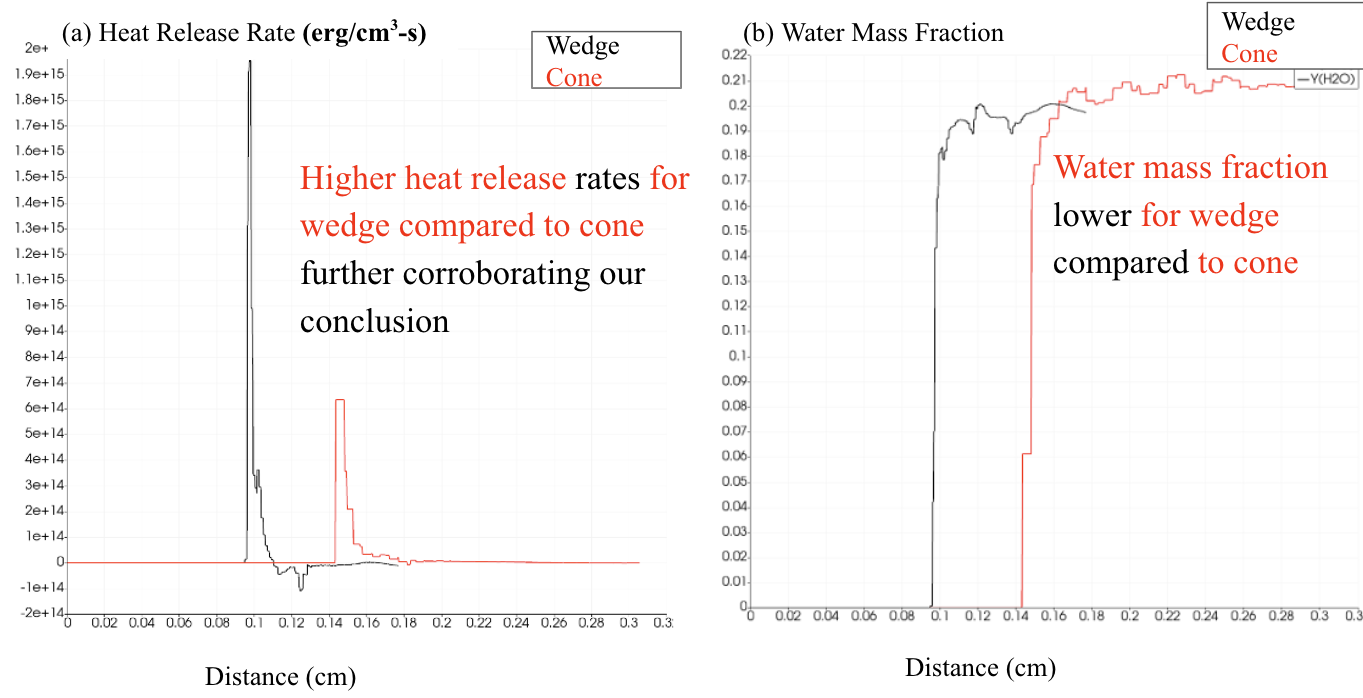}
    \caption{Comparison of thermochemical profiles extracted along the ODW-normal mid-plane sampling lines $\mathrm{AA'}$ for the 3D wedge (black) and 3D full cone (red) at $t = 3.5\ \mu\mathrm{s}$:
    (a)~volumetric heat release rate (HRR) and
    (b)~\ce{H2O} mass fraction.
    The wedge exhibits a substantially higher peak heat release rate, whereas the cone exhibits a slightly higher downstream water mass fraction despite its lower post-detonation temperatures.}
    \label{fig:ch7_hrr_h2o_comp}
\end{figure*}

\begin{figure*}[tp]
    \centering
    \includegraphics[width=0.98\textwidth,height=0.78\textheight,keepaspectratio]{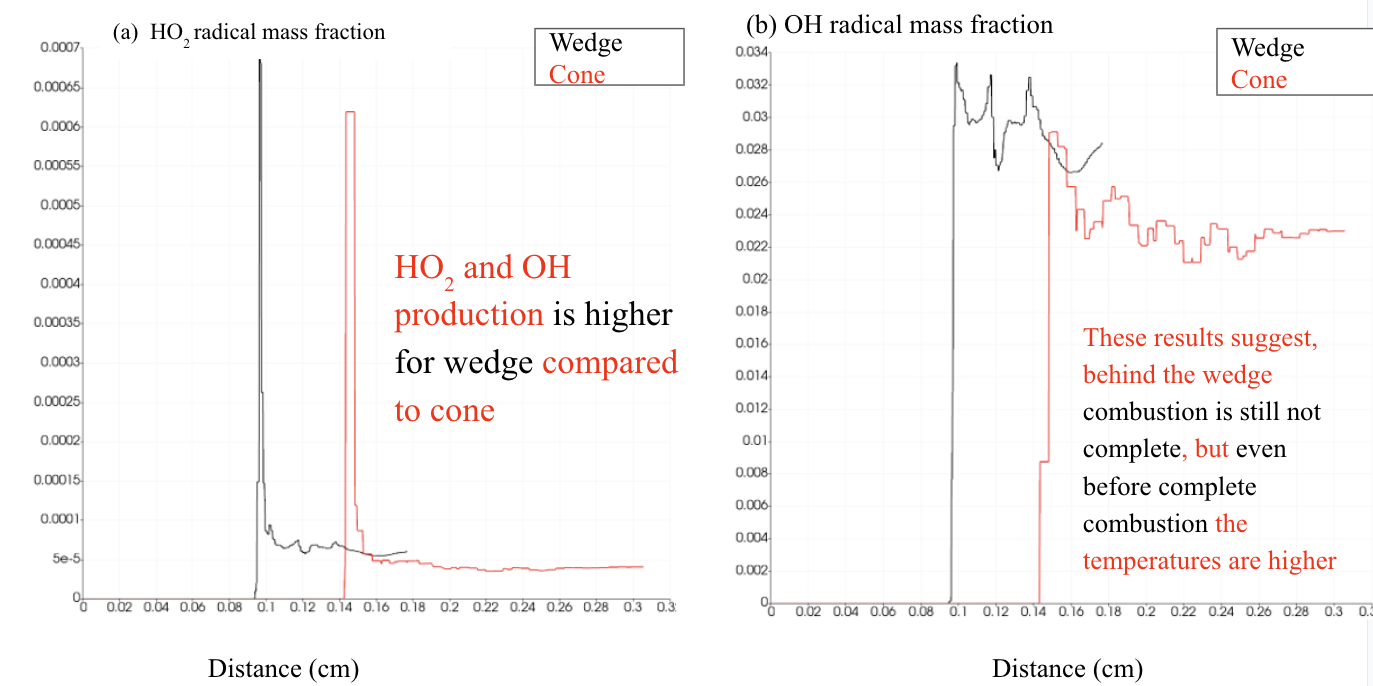}
    \caption{Comparison of radical mass fraction profiles extracted along the ODW-normal mid-plane sampling lines $\mathrm{AA'}$ for the 3D wedge (black) and 3D full cone (red) at $t = 3.5\ \mu\mathrm{s}$:
    (a)~\ce{HO2} radical mass fraction and
    (b)~\ce{OH} radical mass fraction.
    The wedge exhibits higher peak radical mass fractions, with elevated \ce{OH} concentrations persisting within the sampled post-detonation region.}
    \label{fig:ch7_ho2_oh_comp}
\end{figure*}

The sampling lines traverse the upstream unreacted mixture, the leading detonation front, and the high-temperature post-detonation region, allowing the differences in the gas-dynamic jumps, local chemical heat release, and subsequent species evolution to be examined. The profiles are presented as a function of distance along the respective sampling lines, with the 3D wedge and 3D cone represented by black and red curves, respectively, in Figs.~\ref{fig:ch7_temp_mach_comp}--\ref{fig:ch7_ho2_oh_comp}.

Since the sampling lines have different lengths and originate at different spatial locations relative to the respective ODW fronts, the leading wave is encountered at different distances along the two lines ($\approx 0.095\ \mathrm{cm}$ for the wedge and $\approx 0.145\ \mathrm{cm}$ for the cone). These differences in the absolute sampling coordinates should not be interpreted directly as differences in the induction length. Instead, the gas-dynamic and thermochemical structures are compared relative to the respective leading wave locations.

\paragraph{Temperature and Mach Number Profiles.}

As shown in Fig.~\ref{fig:ch7_temp_mach_comp}(a), both configurations exhibit the same upstream static temperature ($T_{\mathrm{in}} = 929.8\ \mathrm{K}$), followed by a sharp temperature rise upon crossing the leading ODW front. However, the magnitude of the temperature increase differs considerably between the two compression geometries.

The wedge-induced ODW reaches a peak static temperature of approximately $3500\text{--}3520\ \mathrm{K}$, compared to approximately $3300\text{--}3310\ \mathrm{K}$ for the cone. Following the initial temperature rise, the wedge maintains substantially higher temperatures throughout the sampled post-detonation region, with representative downstream values of approximately $3350\text{--}3400\ \mathrm{K}$. In contrast, the cone exhibits a comparatively lower post-detonation temperature of approximately $3150\text{--}3200\ \mathrm{K}$. The difference of approximately $200\ \mathrm{K}$ persists well beyond the initial heat release region, indicating that the higher thermal loading on the wedge is not restricted to a localized temperature overshoot immediately behind the leading front.

The Mach number profiles in Fig.~\ref{fig:ch7_temp_mach_comp}(b) exhibit a corresponding difference in the gas-dynamic response. Starting from an identical upstream Mach number of approximately $3.8$, the wedge undergoes a substantially larger reduction in the local Mach number across the leading ODW. Representative post-detonation Mach numbers range from approximately $1.45$ to $1.70$ for the wedge, compared to approximately $1.80$ to $2.00$ for the cone, with localized fluctuations about these values.

The lower Mach numbers behind the wedge reflect the combined influence of stronger flow deceleration and the increased local speed of sound associated with its higher post-detonation temperatures. Taken together, the temperature and Mach number profiles are consistent with a stronger compression process on the planar wedge than on the axisymmetric cone.

Furthermore, both configurations exhibit localized fluctuations in the post-detonation temperature and Mach number profiles rather than a strictly monotonic relaxation toward a uniform downstream state. These fluctuations are consistent with the spatially non-uniform reacting flow structures associated with the cellular ODW fronts discussed in the preceding sections.

\paragraph{Heat Release Rate and Product Formation.}

The differences in post-detonation thermal states are further corroborated by the volumetric heat release rate profiles in Fig.~\ref{fig:ch7_hrr_h2o_comp}(a). In both configurations, the heat release remains negligible in the upstream unreacted mixture before increasing sharply within the reaction region immediately behind the leading ODW front. However, the wedge exhibits a considerably more pronounced and spatially localized heat release peak.

The peak volumetric heat release rate on the wedge reaches approximately $1.95 \times 10^{15}\ \mathrm{erg/(cm^3\cdot s)}$, compared to approximately $6.4 \times 10^{14}\ \mathrm{erg/(cm^3\cdot s)}$ on the cone. Thus, the peak local heat release intensity on the wedge is approximately $3.0\times$ that on the cone, providing direct thermochemical evidence of a substantially more intense local reaction process.

Beyond the initial heat release peak, both profiles exhibit a rapid reduction in the local heat release rate. However, the wedge additionally exhibits localized regions of negative net heat release downstream of the principal exothermic reaction region. These endothermic excursions are consistent with the increased significance of endothermic chemical processes, including thermal dissociation, at the elevated temperatures encountered behind the wedge-induced ODW. Identifying the individual reaction pathways responsible for these excursions would require further examination of the corresponding reaction-specific heat release contributions.

Interestingly, despite the considerably higher peak heat release rate and post-detonation temperature on the wedge, the downstream \ce{H2O} mass fraction remains slightly lower than that observed on the cone, as shown in Fig.~\ref{fig:ch7_hrr_h2o_comp}(b).

Following the initial reaction region, the wedge attains a representative water mass fraction of approximately $0.195\text{--}0.200$, whereas the cone gradually approaches values of approximately $0.205\text{--}0.210$. The cone therefore exhibits a higher downstream water mass fraction by approximately $0.01$ in absolute mass fraction, despite its substantially lower peak volumetric heat release rate.

This apparent contrast between the local heat release intensity and the downstream product concentration is consistent with the different thermochemical states established by the two compression geometries. The higher temperatures behind the wedge favor the persistence of radical species and may promote the thermal dissociation of stable combustion products. The lower temperatures behind the cone, by contrast, are more favorable to the retention of stable products such as \ce{H2O}. Differences in the sampled post-detonation residence times and the extent of chemical relaxation may also contribute to the observed disparity.

Consequently, a higher local peak heat release rate does not necessarily imply a higher downstream water mass fraction. Similarly, the lower water mass fraction observed on the wedge cannot, in isolation, be interpreted as evidence of a lower overall combustion efficiency or incomplete fuel consumption.

\paragraph{Radical Mass Fraction Profiles.}

To further examine the differences in the thermochemical structure of the wedge- and cone-induced ODWs, the mass fraction profiles of the intermediate radical species \ce{HO2} and \ce{OH} are compared in Fig.~\ref{fig:ch7_ho2_oh_comp}. These species provide complementary indications of the chemical structure within the principal reaction region and the subsequent high-temperature reacting flow.

The \ce{HO2} mass fraction profiles in Fig.~\ref{fig:ch7_ho2_oh_comp}(a) exhibit a sharp and highly localized peak near the leading reaction region, followed by a rapid reduction as the flow proceeds into the high-temperature post-detonation region. The peak \ce{HO2} mass fraction is approximately $6.8 \times 10^{-4}$ on the wedge, compared to approximately $6.2 \times 10^{-4}$ on the cone, corresponding to an approximately $10\%$ higher peak value on the wedge.

The \ce{HO2} peak on the wedge is also more sharply localized along the sampled coordinate, consistent with the narrower and more intense heat release region observed in Fig.~\ref{fig:ch7_hrr_h2o_comp}(a). Following the principal reaction region, the \ce{HO2} mass fraction decreases by approximately an order of magnitude in both configurations. The downstream values remain comparatively higher over much of the sampled wedge profile, while the cone exhibits a gradual relaxation toward approximately $4 \times 10^{-5}$.

In contrast to the sharply localized \ce{HO2} profiles, the \ce{OH} mass fraction remains appreciable throughout the high-temperature post-detonation region, as illustrated in Fig.~\ref{fig:ch7_ho2_oh_comp}(b). The wedge exhibits a peak \ce{OH} mass fraction of approximately $0.033$, compared to approximately $0.029$ on the cone, corresponding to an approximately $14\%$ higher peak value.

The difference in \ce{OH} mass fraction persists farther downstream, where the wedge exhibits localized fluctuations predominantly within the range of $0.027\text{--}0.032$, whereas the cone gradually relaxes toward a comparatively lower value of approximately $0.023$. The elevated downstream \ce{OH} mass fraction on the wedge is consistent with the higher post-detonation temperatures observed in Fig.~\ref{fig:ch7_temp_mach_comp}(a) and the comparatively lower water mass fraction observed in Fig.~\ref{fig:ch7_hrr_h2o_comp}(b).

Taken together, the radical and product species profiles indicate that the two configurations establish distinct post-detonation thermochemical states, despite utilizing identical upstream mixture conditions. The wedge exhibits a more intense localized reaction region and elevated radical mass fractions within the high-temperature post-detonation flow, whereas the cone exhibits a comparatively lower-temperature reacting region with greater downstream accumulation of stable water molecules.

\subsubsection{Physical Interpretation of Planar and Conical Compression}

The principal quantitative differences extracted from the ODW-normal profiles in Figs.~\ref{fig:ch7_temp_mach_comp}--\ref{fig:ch7_ho2_oh_comp} are summarized in Table~\ref{tab:ch7_normal_jumps}.

\begin{table*}[tp]
\centering
\caption{Comparison of representative gas-dynamic and thermochemical statistics extracted along the ODW-normal mid-plane sampling lines $\mathrm{AA'}$ for the 3D wedge and 3D full cone at $t = 3.5\ \mu\mathrm{s}$. The reported quantities characterize the local sampled profiles rather than spatially averaged or asymptotic equilibrium states.}
\label{tab:ch7_normal_jumps}
\footnotesize
\resizebox{\textwidth}{!}{%
\begin{tabular}{@{}lccc@{}}
\toprule
\textbf{Quantity along ODW-normal $\mathrm{AA'}$}
& \textbf{3D Wedge}
& \textbf{3D Cone}
& \textbf{Wedge/Cone} \\
\midrule

Upstream static temperature ($\mathrm{K}$)
& $929.8$
& $929.8$
& $1.00$ \\

Upstream Mach number
& $\approx 3.8$
& $\approx 3.8$
& $1.00$ \\

Peak static temperature, $T_{\mathrm{peak}}$ ($\mathrm{K}$)
& $\approx 3520$
& $\approx 3310$
& $1.06$ \\

Representative post-ODW temperature ($\mathrm{K}$)
& $3350\text{--}3400$
& $3150\text{--}3200$
& $\approx 1.06$ \\

Representative post-ODW Mach number
& $1.45\text{--}1.70$
& $1.80\text{--}2.00$
& $\approx 0.83$ \\

Peak volumetric HRR ($\mathrm{erg/(cm^3\cdot s)}$)
& $1.95 \times 10^{15}$
& $6.4 \times 10^{14}$
& $3.05$ \\

Representative post-ODW \ce{H2O} mass fraction
& $0.195\text{--}0.200$
& $0.205\text{--}0.210$
& $\approx 0.95$ \\

Peak \ce{HO2} mass fraction
& $6.8 \times 10^{-4}$
& $6.2 \times 10^{-4}$
& $1.10$ \\

Peak \ce{OH} mass fraction
& $0.033$
& $0.029$
& $1.14$ \\

\bottomrule
\end{tabular}%
}

\vspace{0.1cm}
\begin{minipage}{\textwidth}
\scriptsize
For quantities reported as ranges, the wedge-to-cone ratios are estimated using the corresponding range midpoints.
\end{minipage}
\end{table*}

The collective geometric, gas-dynamic, and thermochemical differences observed between the 3D wedge and cone can be primarily attributed to the additional gas-dynamic relief inherent to axisymmetric conical compression. For the extruded planar wedge, the mean compression process remains predominantly two-dimensional within the streamwise--wall-normal plane, even in the presence of three-dimensional spanwise cellular structures. The periodic spanwise boundaries permit the development of spanwise flow disturbances but do not introduce the systematic geometric divergence characteristic of the conical configuration.

In contrast, the axisymmetric cone permits additional lateral flow relief (along the azimuth) associated with the radial divergence of the post-shock streamlines, analogous to the classical Taylor--Maccoll description of non-reacting conical supersonic flow. This additional azimuthal geometric relief attenuates the overall compression imposed by the leading wave and results in a comparatively weaker reacting shock structure.

The influence of this geometric relief is evident across the different quantitative measures examined in the present study. The weaker compression associated with the cone increases the spatial distance required for detonation initiation, reduces the OSW and ODW angles relative to the solid surface, and establishes lower post-detonation temperatures and higher post-detonation Mach numbers. These differences are further reflected in the chemical structure of the resulting ODW, with a substantially lower peak local heat release rate and lower radical mass fractions on the cone.

Of particular significance is the disproportionate sensitivity of the chemical heat release intensity relative to the post-detonation temperature. Although the peak static temperature on the wedge exceeds that on the cone by only approximately $6\%$, the corresponding peak volumetric heat release rate is approximately $3\times$ larger. This contrast is consistent with the strong nonlinear dependence of chemical reaction rates on the local thermodynamic state, highlighting the considerable influence of compression geometry on the chemical intensity of the ODW.

From a propulsion design perspective, these quantitative results highlight a fundamental trade-off between planar and axisymmetric compression geometries. The planar wedge promotes detonation initiation over a substantially shorter spatial distance and establishes a stronger local reacting wave, potentially enabling a more compact detonation-based combustion region. However, the associated higher thermal loading and greater reduction in local Mach number may introduce additional constraints on the combustor and downstream flow development.

The axisymmetric cone, by contrast, exhibits weaker compression, shallower stabilization angles, lower peak chemical heat release intensity, and higher post-detonation Mach numbers, potentially offering greater flexibility in the management of thermal loading and supersonic flow retention. These advantages, however, are accompanied by substantially longer spatial development scales for both detonation initiation and cellular development, necessitating a correspondingly larger computational and physical domain to capture the complete ODW structure.

Although both compression geometries preserve the same qualitative five-zone spatial hierarchy, their quantitative gas-dynamic and thermochemical characteristics differ substantially. The present comparison therefore establishes that the choice of compression geometry influences not only the macroscopic ODW stabilization characteristics, but also the local chemical heat release intensity, radical concentrations, product species distributions, and characteristic spatial development scales of the resulting three-dimensional cellular detonation.

\section{Conclusions}
\label{sec:ch7_conclusions}

High-resolution, three-dimensional viscous reacting Navier--Stokes simulations of wedge-induced and cone-induced stoichiometric \ce{H2}/air ODWs were performed using AMReX-Combustion PeleC with AMR and a detailed 9-species, 21-reaction chemical kinetic mechanism. By maintaining identical inflow thermochemical conditions and compression angles ($\theta = 24^\circ$) across the 2D wedge, 3D extruded wedge, small quarter-cone, large quarter-cone, and full-cone configurations, we systematically examined the influence of three-dimensionality, compression geometry, computational domain size, and lateral boundary conditions on ODW stabilization and cellular development. The main conclusions of this study are summarized as follows:

\begin{enumerate}

    \item \textbf{Computational Domain Design and Boundary-Condition Sensitivity:}
    Accurately capturing the spatial development of three-dimensional ODWs requires tailoring the computational domain to the characteristic detonation initiation and cellular development scales of the compression geometry. While the compact 3D wedge domain ($0.5 \times 0.375 \times 0.5\ \mathrm{cm}^3$) permits a finest spatial resolution of $2.44\ \mu\mathrm{m}$, the considerably larger full-cone domain ($3.0 \times 3.0 \times 1.5\ \mathrm{cm}^3$) necessitates a coarser resolution of $9.76\ \mu\mathrm{m}$ within the available computational resources of 80 NVIDIA H100 GPUs. Furthermore, imposing symmetry boundary conditions introduces artificial transverse wave reflections, resulting in early surface bumps on the wedge, systematic diamond-shaped cell distortion near the quarter-cone symmetry planes, and localized decoupling bulges within the pseudo-cellular region. Extending the conical domain to the complete $360^\circ$ circumference suppresses these artifacts, demonstrating the importance of lateral boundary-condition selection in accurately resolving three-dimensional cellular detonation structures.

    \item \textbf{Domain-Length Requirements for Conical ODW Development:}
    The systematically expanded quarter-cone and full-cone simulations demonstrate that the characteristic spatial development scales of a conical ODW substantially exceed those of a planar wedge-induced ODW. The small $0.5\ \mathrm{cm}$ axial quarter-cone domain captures only the elongated attached OSW and smooth ZND-like ODW regions, with negligible downstream cellular development. Extending the axial domain to $1.5\ \mathrm{cm}$ enables the resolution of all successive cellular regimes. Although the coarse ($4.88\ \mu\mathrm{m}$) and fine ($2.44\ \mu\mathrm{m}$) small quarter-cone simulations exhibit differences in their early transient stabilization behavior, both recover comparable quasi-steady macroscopic wave structures. These results motivate the use of larger computational domains for investigating the downstream morphology of conical ODWs, while highlighting the distinction between resolving the macroscopic wave structure and resolving the finer-scale cellular and thermochemical features.

    \item \textbf{Five-Zone Spatial Hierarchy Across Planar and Conical ODWs:}
    Both the 3D wedge and 3D conical configurations exhibit a common five-zone spatial hierarchy along the ODW front: an attached OSW (Zone~A), a smooth ZND-like ODW (Zone~B), a pseudo-cellular region (Zone~C), an irregular cellular region (Zone~D), and a downstream regular cellular region (Zone~E). The respective front-wise zone lengths are $0.080$, $0.107$, $0.060$, $0.221$, and $0.080\ \mathrm{cm}$ for the 3D wedge, compared to $0.33$, $0.26$, $0.14$, $0.54$, and $0.58\ \mathrm{cm}$ for the 3D full cone. The persistence of this hierarchy across both planar and axisymmetric compression geometries, including the full cone without meridional symmetry confinement, establishes its robustness under the present operating conditions. However, the compact wedge domain captures primarily the initial relaxation toward regular cellularity within Zone~E, whereas the longer conical domain exhibits a more extensively developed regular cellular region. A longer wedge domain is therefore required to characterize the asymptotic cellular dimensions and complete downstream relaxation of Zone~E, rather than to establish its existence.

    \item \textbf{Transverse Wave Topology and the Role of Three-Dimensionality:}
    The transition from pseudo-cellular to fully cellular ODWs is governed by the development and interaction of distinct transverse wave families. In the 3D wedge, the predominantly three-sided pseudo-cellular structures of Zone~C are characterized by the presence of LRTWs and the absence of RRTWs. The subsequent emergence of RRTWs and their interaction with the diagonally oriented BRTWs and FRTWs produce irregular cells with four or more sides in Zone~D, followed by their progressive organization into a more regular cellular array in Zone~E. The transverse wave topology thus provides a physical criterion for distinguishing the successive cellular regimes beyond differences in cell size and surface corrugation alone. Comparing the 2D and 3D wedge configurations at $t = 3.5\ \mu\mathrm{s}$ reveals that three-dimensionality substantially reduces the spatial extent of the pseudo-cellular region, from $0.316\ \mathrm{cm}$ to $0.060\ \mathrm{cm}$, while retaining comparable OSW lengths and wave stabilization angles. The principal influence of three-dimensionality on the planar wedge is therefore manifested in the downstream transverse wave interactions and cellular development, rather than in a substantial modification of the macroscopic OSW-to-ODW transition geometry. On the full cone, the circumferentially non-uniform development of cellular structures additionally demonstrates that the boundaries between successive morphological regimes need not be perfectly axisymmetric.

    \item \textbf{Three-Dimensional Jetting and Internal Post-Detonation Flow Structure:}
    The internal and external three-dimensional visualizations reveal that the development of cellularity along the leading ODW front is accompanied by substantial deformation of the underlying reacting flow. In the conical configuration, collisions between circumferentially propagating azimuthal transverse waves (ATWs) are associated with localized radial jetting. Analogous jetting structures are observed on the planar wedge following the interaction of Back Running TWs (BRTWs) and Front Running TWs (FRTWs), indicating that transverse-wave-induced jetting is not restricted to a particular compression geometry. Furthermore, the clipped, side, and backside visualizations expose highly distorted, folded, and interconnected internal iso-surfaces consistent with three-dimensional shear-layer roll-up originating from the cellular triple points. The coexistence of comparatively regular leading-front cellular structures and highly complex internal reacting layers demonstrates that increased regularity of the external detonation front does not necessarily imply a corresponding simplification of the underlying post-detonation flow.

    \item \textbf{Characteristic Pseudo-Cellular and Cellular Length Scales:}
    Despite substantial differences in the macroscopic wave geometry and front-wise zone lengths, the characteristic pseudo-cell spacing remains approximately $0.03 \pm 0.01\ \mathrm{cm}$ across the 2D wedge, 3D wedge, and 3D full-cone configurations. This suggests that the characteristic pseudo-cell spacing is comparatively less sensitive to compression geometry and dimensionality than the spatial extent of the pseudo-cellular regime itself. In contrast, the characteristic cellular width differs considerably between the 3D wedge ($0.045 \pm 0.01\ \mathrm{cm}$) and the regular cellular region of the 3D full cone ($0.02 \pm 0.01\ \mathrm{cm}$). However, the incomplete downstream relaxation of the wedge-induced cellular structures and the differences in spatial resolution between the two configurations preclude attributing this disparity exclusively to compression geometry.

    \item \textbf{Stronger Gas-Dynamic Compression and Chemical Heat Release on the Wedge:}
    The direct, single-solver comparison at $t = 3.5\ \mu\mathrm{s}$ demonstrates that the planar wedge sustains a substantially stronger ODW than the axisymmetric cone under identical inflow conditions and compression angles. Relative to the 3D full cone, the 3D wedge exhibits a fourfold shorter OSW length ($0.08\ \mathrm{cm}$ vs.\ $0.32\ \mathrm{cm}$), steeper OSW and ODW angles relative to the solid wall ($14.8^\circ$ and $25.12^\circ$ vs.\ $9.4^\circ$ and $10.0^\circ$, respectively), and a considerably more compact spatial development of the successive morphological zones. The ODW-normal thermochemical profiles further reveal approximately $200\ \mathrm{K}$ higher representative post-detonation temperatures ($3350\text{--}3400\ \mathrm{K}$ vs.\ $3150\text{--}3200\ \mathrm{K}$), lower post-detonation Mach numbers ($1.45\text{--}1.70$ vs.\ $1.80\text{--}2.00$), and an approximately threefold higher resolved peak volumetric heat release rate ($1.95 \times 10^{15}$ vs.\ $6.4 \times 10^{14}\ \mathrm{erg/(cm^3\cdot s)}$) on the wedge. The peak \ce{HO2} and \ce{OH} radical mass fractions are also approximately $10\%$ and $14\%$ higher, respectively, on the wedge. These differences are consistent with the additional azimuthal gas-dynamic relief associated with the geometric divergence of the post-shock flow over an axisymmetric cone, which attenuates compression and extends the spatial distance required for detonation initiation. Nevertheless, the quantitative difference in peak chemical heat release should be interpreted in conjunction with the differing reaction-zone resolutions of the wedge and full-cone simulations.

    \item \textbf{Geometry-Dependent Post-Detonation Thermochemical States:}
    Despite its higher peak volumetric heat release rate and post-detonation temperatures, the wedge exhibits a slightly lower downstream \ce{H2O} mass fraction ($0.195\text{--}0.200$) than the cone ($0.205\text{--}0.210$), alongside elevated radical mass fractions and localized endothermic excursions downstream of the principal heat release region. These observations are consistent with the increased significance of thermal dissociation and the persistence of radical species at the higher temperatures established behind the wedge-induced ODW, although differences in chemical relaxation and residence time may also contribute. Consequently, the strength of the local reacting wave, peak chemical heat release intensity, and downstream stable product concentrations represent distinct characteristics of the ODW and need not exhibit the same dependence on compression geometry.

\end{enumerate}

Taken together, the present results establish a unified qualitative framework for the spatial development of three-dimensional wedge-induced and cone-induced ODWs. While the five-zone morphological hierarchy is preserved across both compression geometries, the macroscopic wave angles, detonation initiation distances, cellular development scales, and local thermochemical states remain strongly geometry-dependent. In particular, three-dimensionality primarily governs the topology and interaction of transverse wave structures, whereas the distinction between planar and axisymmetric compression substantially influences the overall wave strength and spatial development of the ODW.

From an ODW-based hypersonic propulsion perspective, these results highlight an important trade-off between planar and axisymmetric compression geometries. The planar wedge promotes detonation initiation over a shorter spatial distance and establishes a more intense local reacting wave, potentially enabling more compact detonation-based combustion regions, albeit with higher thermal loading and a greater reduction in the local Mach number. The axisymmetric cone, by contrast, provides additional gas-dynamic relief, resulting in weaker compression, shallower stabilization angles, lower peak heat release intensity, and higher post-detonation Mach numbers, at the expense of substantially longer spatial development scales. These differences emphasize the importance of accounting for both compression geometry and inherently three-dimensional cellular dynamics when designing and evaluating ODW-based propulsion configurations.

Future work will focus on extending the 3D wedge domain to capture the complete relaxation of Zone~E, advancing the full-cone simulations toward asymptotic wave-angle stabilization, and performing systematic resolution-sensitivity studies of the cellular structures and ODW-normal thermochemical profiles. Access to GPUs with larger memory capacities would additionally enable finer spatial resolutions across the complete $360^\circ$ conical domain. Further quantitative characterization of the three-dimensional transverse-wave-induced jetting in both types of ODWs, triple-point shear-layer instabilities, and their associated vortical structures will provide a more comprehensive understanding of the coupling between cellular wave-front dynamics and the underlying three-dimensional reacting flow similar to our previous study~\cite{Ramachandran2024}. In addition, the use of in-situ visualization techniques to get three-dimensional animations of the development of the ODW surface will also enable delineation of the exact mechanisms responsible for the formation of the transverse wave families identified in the current study. While the authors have elucidated this aspect in two-dimensions in Ref~\cite{Ramachandran2024}, a corresponding three-dimensional study will shed further light on the systematic differences between two and three-dimensional numerical simulations of ODWs.

\section*{Author contributions}
\textbf{Suryanarayan Ramachandran:} Conceptualization, Methodology, Software, Validation, Formal analysis, Investigation, Data curation, Resources, Writing -- Original Draft, Visualization. \textbf{Suo Yang:} Conceptualization, Methodology, Formal analysis, Investigation, Funding acquisition, Resources, Writing -- Review \& Editing, Supervision, Project administration.

\section*{Competing interests}
The authors declare that they have no known competing financial interests or personal relationships that could have appeared to influence the work reported in this paper.

\section*{Acknowledgments}
This work is supported by the Air Force Office of Scientific Research (AFOSR) grant under Award No.\ FA9550-24-1-0148 under the supervision of project monitor Dr.\ Chiping Li. S.\ Ramachandran was partially supported by DSI-MnDRIVE (Data Science Initiative - Minnesota's Discovery, Research, and InnoVation Economy) Graduate Assistantship Award. GPU computational resources provided by the National Laboratories of the Rockies (formerly National Renewable Energy Lab) on the Kestrel supercomputing facility are gratefully acknowledged.

\section*{Use of Generative AI}
The authors used ChatGPT (OpenAI) and Gemini (Google) to improve the language and grammatical flow of the manuscript. 
\FloatBarrier

\bibliographystyle{unsrtnat}
\bibliography{cnf-refs}

\end{document}